\documentclass[apj,twocolumn]{openjournal}
\usepackage{natbib} 
\usepackage[dvipsnames]{xcolor}
\usepackage{aas_macros} 
\usepackage{amssymb}
\usepackage{amsmath}
\usepackage[title]{appendix}
\usepackage{hyperref}	% Hyperlinks
\hypersetup{colorlinks=true,linkcolor=blue,citecolor=blue,filecolor=blue,urlcolor=blue}
\usepackage{soul}                          % provides \hl{} for highlighting
\usepackage{xspace}
\usepackage{booktabs}
\usepackage{savesym}
\savesymbol{tablenum}
\usepackage{siunitx}
\usepackage{pifont}
\usepackage{lipsum}
\restoresymbol{SIX}{tablenum}

\DeclareSIUnit\Msun{\ensuremath{M_\odot}}
\DeclareSIUnit\Zsun{\ensuremath{Z_\odot}}
\DeclareSIUnit\hred{\ensuremath{\textit{h}}}

\definecolor{eff_sf}{RGB}{36, 104, 126}
\definecolor{burst_sf}{RGB}{154, 187, 107}
\definecolor{variable_imf}{RGB}{242, 148, 13}
\definecolor{high_eff}{RGB}{167, 28, 71}

\newcommand{\OG}[0]{\textit{efficient star formation}}
\newcommand{\SF}[0]{\textit{bursty star formation}}
\newcommand{\IMF}[0]{\textit{variable IMF}}
\newcommand{\ISM}[0]{\textit{high $\epsilon_{\rm ff}$, HN}}


\begin{document}

\title[]{Decrypting The Physics of Strong-Line Metallicity Calibrations with MEGATRON:\\
The Importance of ISM Conditions Driven by Cycles of Bursty Star Formation\vspace{-15mm}}
\author
{Nicholas Choustikov$^{1,2,3*}$, 
Isaac Laseter$^{4,5}$, 
Harley Katz$^{6,7}$, 
Joris Witstok$^{8,9}$,
Alex J. Cameron$^{8,9}$,\\
Yuki Isobe$^{1,2}$,
Martin P. Rey$^{10}$,
Matthew Quilt$^{11}$,
Stavros Fakiolas$^{3}$,
Kosei Matsumoto$^{12}$,\\
Adrianne Slyz$^{3}$,
Julien Devriendt$^{3}$,
and Corentin Cadiou$^{13}$
}
\thanks{$^*$E-mail: \href{nc538@cam.ac.uk}{nc538@cam.ac.uk}}

\affiliation{$^{1}$Kavli Institute for Cosmology, University of Cambridge, Madingley Road, Cambridge CB3 0HA, UK}
\affiliation{$^{2}$Institute of Astronomy, University of Cambridge, Madingley Road, Cambridge CB3 0HA, UK}
\affiliation{$^{3}$Sub-department of Astrophysics, University of Oxford, Keble Road, Oxford OX1 3RH, United Kingdom}
\affiliation{$^{4}$Department of Astronomy, University of Wisconsin-Madison, Madison, WI 53706, USA}
\affiliation{$^{5}$Department of Astronomy, University of California-Berkeley, Berkeley, CA 94720, USA}
\affiliation{$^{6}$Department of Astronomy \& Astrophysics, University of Chicago, 5640 S Ellis Avenue, Chicago, IL 60637, USA}
\affiliation{$^{7}$Kavli Institute for Cosmological Physics, University of Chicago, Chicago IL 60637, USA}
\affiliation{$^{8}$Cosmic Dawn Center (DAWN), Copenhagen, Denmark}
\affiliation{$^{9}$Niels Bohr Institute, University of Copenhagen, Jagtvej 128, DK-2200 Copenhagen, Denmark}
\affiliation{$^{10}$University of Bath, Department of Physics, Claverton Down, Bath, BA2 7AY, UK}
\affiliation{$^{11}$School of Physics \& Astronomy, University of Southampton, Southampton SO17 1BJ, United Kingdom}
\affiliation{$^{12}$Department of Physics and Astronomy, Universiteit Gent, Proeftuinstraat 86 N3, B-9000 Gent, Belgium}
\affiliation{$^{13}$Institut d'Astrophysique de Paris, Sorbonne Université, CNRS, UMR 7095, 98 bis bd Arago, 75014 Paris, France}

\begin{abstract}
\noindent Strong-line calibrations are a crucial tool to constrain the gas-phase metallicity of high-redshift galaxies with JWST. However, empirical calibrators remain sparse in the extremely metal-poor, high-ionization regime. We use the high-resolution cosmological {\small MEGATRON} simulations in which emission lines are a direct prediction from non-equilibrium ionic abundances modelled on-the-fly in a multi-phase interstellar medium (ISM), to investigate the physics underlying these calibrations. We find that the bursty cycle of star-formation in the high-redshift Universe drives intrinsic scatter in metallicity calibrations based on line ratios such as $\rm R3=\log({\rm [O~{\small III}]~\lambda5007/H\beta})$. As galaxies cycle through episodes of extreme starbursts into feedback-regulated and quenched phases, ISM density and ionization parameter evolve along a characteristic track set by radiation and supernovae feedback. These evolving ISM properties introduce variance in metallicity calibrations along with observed trends with Balmer equivalent width and imply that R3 calibrations are strongly sample-dependent, since selection criteria preferentially isolate particular phases of the burst cycle. We therefore propose a new metallicity diagnostic which combines R3 with ${\rm H\beta}/L_{\rm UV}$, a tracer of recent burstiness, to correct for the effects of recent star formation history on ISM conditions. This calibration generalises well to held-out ultra-faint galaxies down to $12+\log({\rm O/H})\sim5.4$, yielding a median absolute error of $\sim 0.07\,\rm dex$, compared to $\sim 0.13\,\rm dex$ for R3 alone. Incorporating SED-derived star formation histories can further improve constraints. Ultimately, we argue that strong-line calibrations informed by the recent star formation history are therefore essential for robust metallicity estimates of metal-poor galaxies at high-redshift.
\end{abstract}

\section{Introduction}

\noindent Before galaxies as we know them formed, the baryonic content of the Universe was primordial: consisting predominantly of hydrogen and helium as established by Big Bang nucleosynthesis (BBN, \citealt{Alpher:1948,Alpher:1950}). Into this void, the first stars to form (Population III, see reviews by \citealt{Klessen:2023,Venditti:2026}) began to appear at redshift $z\sim 30$, kickstarting the process of stellar nucleosynthesis \citep{Burbidge:1957}. Eventually, as the cycle continued and metal-enriched population II stars became commonplace, galaxies began to mature and establish the \textit{Cosmic Baryon Cycle} (see review by \citealt{Maiolino:2019}). Here, \textit{metals} (elements heavier than helium) uniquely trace the Baryon Cycle, being produced, recycled, mixed, accreted, and ejected (see Figure 8 of \citealt{Han:2026}) over spatial scales ranging from the interstellar medium (ISM) to the intergalactic medium (IGM) and time scales ranging from that of type II supernovae ($\sim~10~{\rm Myr}$) to IGM gas accretion ($\sim1~{\rm Gyr}$). Once this process has reached equilibrium, galactic scaling relations between the stellar mass and metallicity\footnote{Quantified with the oxygen-to-hydrogen ratio as $12 + \log({\rm O/H})$.} (the mass-metallicity relation, MZR; \citealt{Lequeux:1979,Tremonti:2004}) alongside the combination of these with the star formation rate (the fundamental-metallicity-relation, FMR; \citealt{Mannucci:2010,Andrews:2013}) were established.

Understanding the appearance of these scaling relations in the low-metallicity regime is a key goal of the \textit{James Webb Space Telescope} (JWST; \citealt{Gardner:2023}). In particular, the sensitivity and redshift range of the Near-Infrared Spectrograph (NIRSpec; \citealt{Jakobsen:2022}) has provided us with a window to investigate these relations at high redshift. Numerous studies have already reported an observed departure from these relations among low-mass high-redshift galaxies (e.g., \citealt{Heintz:2023,Nakajima:2023,Curti:2023,Curti:2024,Morishita:2024,Chemerynska:2024,Sarkar:2025,Pollock:2025,Stanton:2026,Hsiao:2026}, see also review by \citealt{Stark:2026}), suggesting a departure from equilibrium physics in such systems (see also discussions of similar effects in low-redshift samples by \citealt{Laseter:2026}) that has been reproduced by high-resolution cosmological simulations with a multi-phase ISM and bursty star formation \citep{Choustikov:2026,McClymont:2026}. These findings are consistent with growing evidence of bursty star formation in the early Universe \citep[e.g.,][]{Tacchella:2023,Dressler:2024,Simmonds:2025,Witten:2025,Looser:2025,Looser:2026,Looser:2026b,Clarke:2025,Cole:2025,Rinaldi:2025,Katz:2024b,Baker:2026}.

There are several methods to measure metallicities in high-redshift galaxies, all of which are based on extracting ISM-scale information from emission lines (see review by \citealt{Kewley:2019}). As oxygen recombination lines are considerably weaker than UV/optical strong lines, the `gold standard' is known as the Direct $T_{\rm e}$ method \citep{Peimbert:1967,Osterbrock:2006}. Here, abundances are measured by comparing line fluxes with quantum mechanical emissivities of collisionally excited emission lines (e.g., $[\rm O~{\small III}]~\lambda5007$) to hydrogen recombination lines. The difficulty comes in constraining the electron temperature of the emitting gas; something which can be accomplished if a relevant temperature-sensitive \textit{auroral line} such as $[\rm O~{\small III}]~\lambda 4363$ is observable \citep{Kewley:2019b}. The direct method has been successfully utilised for numerous high redshift galaxies \citep[e.g.,][]{Arellano-Cordova:2022,Arellano-Cordova:2025,Cameron:2023c,Katz:2023b,Curti:2023,Curti:2024,Laseter:2024,Morishita:2024,Pollock:2025,Scholte:2025,Hsiao:2026}. However this is not a representative sample of the overall galaxy population as auroral lines are preferentially produced in hot gas (e.g., \citealt{Dinerstein:1990}, see also Figure 2 of \citealt{Choustikov:2026}). Moreover, auroral lines are intrinsically faint and can not therefore be relied upon in searches for faint extremely metal poor galaxies (EMPGs; $12 + \log({\rm O/H})\lesssim7.3$, \citealt{Kojima:2020,Trussler:2026}), with only several concrete detections \citep[e.g.,][]{Mowla:2024,Cullen:2025}. Furthermore, Population III candidates \citep[e.g.,][]{Maiolino:2024b,Maiolino:2026,Ubler:2026,Reumert:2026,Curti:2026} will necessarily show no oxygen emission, making any application difficult.

A parallel, popular approach to carry out metallicity measurements is to apply \textit{strong line calibrations}. Here, galaxies with auroral line detections are used to empirically calibrate the relationship between some strong line ratio (e.g., $\rm R3 = [O~{\small III}]~\lambda 5007/H\beta$) and direct metallicities. This approach has been established and successfully benchmarked using deep observations of low-redshift galaxy populations \citep[e.g.,][]{Pagel:1979,Pettini:2004,Nagao:2006,Maiolino:2008,Marino:2013,Curti:2020,Nakajima:2022,Rosales-Ortega:2026} and several high-redshift surveys \citep[e.g.,][]{Chakraborty:2025,Sanders:2024,Sanders:2025,Laseter:2024,Scholte:2025,Cataldi:2025,Isobe:2026} as well as theoretical calibrations based on individual photoionization models \citep[e.g.,][]{McGaugh:1991,Charlot:2001,Kewley:2002,Kobulnicky:2004,Dors:2011,Nagao:2011,Morisset:2016,Byler:2020} as well as emission line predictions from galaxy formation simulations (\citealt{Hirschmann:2023b,Cornejo-Cardenas:2025,Yao:2026}, see also discussions in \citealt{Vijayan:2025,Vijayan:2026}). Similarly, a variety of methods have been developed to jointly constrain metallicity from a variety of strong lines. These include Bayesian approaches built around multiple strong line calibrations \citep[e.g.,][]{Brinchmann:2004,Tremonti:2004} as well as tools that fit all available emission lines using either single photoionization models \citep[e.g.,][]{Blanc:2015,ValeAsari:2016,Thomas:2018,Strom:2018,PerezMontero:2014,Li:2025c,KorhonenCuestas:2026} or a combination of multiple emitting regions \citep[e.g.,][]{Marconi:2024,Harikane:2025,Usui:2025,Takagishi:2026,Moreschini:2026}. However, such approaches typically require a large number of observed strong-lines and physically motivated priors in order to suitably constrain the system.

The primary limitation in the use of strong line methods to identify and characterise EMPGs is that they are typically calibrated on more metal-rich galaxy populations, owing to small number of viable targets. The most popular solution relies on the extrapolation of calibrations \citep[e.g.,][]{Vanzella:2026,Asada:2026}. In contrast, to produce better-informed calibrations, photoionisation models can be used to constrain the low-metallicity end \citep[e.g.,][]{Morishita:2025,Nakajima:2026}, a technique that can be combined with deep stacks of large spectroscopic programmes \citep{Isobe:2026}. Unfortunately, each of these approaches can be subject to selection biases. Most notably, auroral detections are most common in highly-ionised galaxies \citep{Sanders:2021}. To address this, \cite{Nakajima:2022} anchored calibrations to EMPGs in SDSS, presenting multiple calibrations per diagnostic based on clear $\rm H\beta$ equivalent width (EW) residuals, thus reducing the underlying dependence on ionization parameter for most diagnostics. Recently, this approach was extended to higher-redshift populations by \cite{Langeroodi:2026}, though it is still an issue, especially for observations with no discernable continuum detection. For an alternative approach, \cite{Laseter:2024} created a novel calibration, termed $\rm \hat{R}$, which is a projection in the R2, R3, and metallicity parameter space that minimizes the metallicity dispersion. While calibrated on the low-redshift \cite{Nakajima:2022} sample, it was found to have excellent agreement for high-redshift observations, with minimal $\rm EW(H\beta)$ residuals. Since then, similar recalibrations have been proposed \citep{Cataldi:2025,Chakraborty:2025}, along with one including neon emission lines \citep{Scholte:2025}.

Finally, it is important to note that both the direct and strong line methods assume that all photons are emitted from a single, uniform region. In reality, temperature inhomogeneities \citep{Cameron:2023}, turbulence in $\rm H~{\small II}$ regions \citep{Xing:2026} and the multi-phase nature of the ISM can all have a strong impact \citep{Harikane:2025,Usui:2025,Moreschini:2026}, due to the fact that different emission lines are all preferentially emitted by gas with different density/temperature/ionisation properties \citep{Choustikov:2026}. Furthermore, high densities can interfere by collisionally de-exciting lines \citep[e.g.,][]{Martinez+2025,Arellano-Cordova:2026,Hsiao:2026b}, as can incorrect models of the ionisation structure of low-metallicity sources \citep{Berg:2021}. The presence of active galactic nuclei (AGN) and X-ray binaries (XRBs) can further bias calibrations due to their hard intrinsic spectra \citep[e.g.,][]{Kubota:2018,Bray:2025}, thus requiring specific recalibrations for electron temperature relations \citep[e.g.,][]{Flury:2026} and strong-line metallicities \citep[e.g.,][]{Hirschmann:2023b}.

In this paper, we aim to address the challenge of strong line calibration physics in EMPGs by exploring the physics that drives intrinsic scatter in these relations and proposing a number of novel calibrations. To do so, we make use of the high-resolution {\small MEGATRON} simulations \citep{Katz:2025b,Cadiou:2025,Rey:2025}. These are a suite of cosmological zoom-in simulations that feature detailed ISM physics coupled through multi-group radiation transfer to an extensive (81 species) non-equilibrium thermochemical network. Using the fact that ionic abundances are self-consistently known throughout the simulation, spectroscopic properties are direct predictions. This unique setup has been shown to reproduce the multi-phase ISM and emission line properties of high-redshift galaxies \citep{Choustikov:2026}, and is particularly suited to the study of EMPGs due to the fact that enrichment from Population III stars is modelled explicitly \citep{Storck:2025}. 

This paper is organised as follows. In Section \ref{sec:method}, we describe the {\small MEGATRON} simulations, alongside our observational methods to measure ISM properties and direct method metallicities. We compare emission line properties of {\small MEGATRON} galaxies to observational samples in Section \ref{sec:ISM} before diving into the physics of strong line calibrations and proposing novel approaches that leverage properties of recent star formation histories in Section \ref{sec:SLC_physics}. Finally, we conclude our results in Section \ref{sec:conclusions}.

Throughout this paper, we consider a number of strong line ratios as metallicity indices. These are defined as follows:

\begin{align}
    \rm R2 &\equiv \rm \log~\frac{[O~{\small II}]~\lambda3727,3729}{H\beta},\nonumber \\
    \rm R3 &\equiv \rm \log~\frac{[O~{\small III}]~\lambda5007}{H\beta},\nonumber \\
    \rm R23 &\equiv \rm log~\frac{[O~{\small II}]~\lambda3727,3729+[O~{\small III}]~\lambda4959,5007}{H\beta},\nonumber \\
    \rm O32 &\equiv \rm log~\frac{[O~{\small III}]~\lambda5007}{[O~{\small II}]~\lambda3727,3729},\nonumber\\
    \rm \hat{R}^{\rm Laseter} &\equiv \rm 0.47\times R2 + 0.88 \times R3,\nonumber \\
    \rm \hat{R}^{\rm Cataldi} &\equiv \rm 0.46\times R2 + 0.88 \times R3,\nonumber 
\end{align}

\begin{align}
    \rm \hat{R}^{\rm Chakraborty} &\equiv \rm 0.18\times R2 + 0.98 \times R3,\nonumber \\
    \rm \hat{RNe} &\equiv \rm 0.47\times log~\frac{[O~{\small II}]~\lambda3727,3729}{H\gamma}\nonumber\\ 
    &\hspace{1cm} \rm+ 0.88 \times log~\frac{[Ne~{\small III}]~\lambda 3869}{H\gamma},\nonumber \\
    \rm C43 &\equiv \rm log~\frac{C~{\small IV}~\lambda\lambda1548,1550}{C~{\small III}]~\lambda\lambda1907,1909},\nonumber \\
    \rm O33 &\equiv \rm log~\frac{[O~{\small III}]~\lambda4363}{[O~{\small III}]~\lambda5007}.\nonumber
\end{align}

\section{Methods}
\label{sec:method}

\subsection{Synthetic Observations from MEGATRON}

\begin{figure*}
    \centering
    \includegraphics[width=0.9\textwidth]{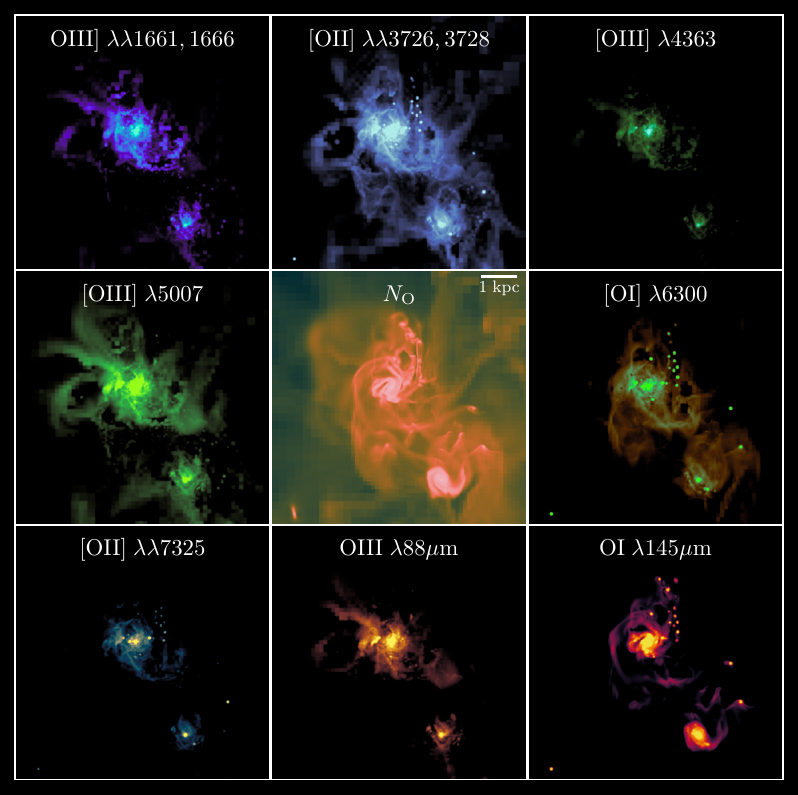}
    \caption{\textbf{Observed and intrinsic oxygen properties of a {\small MEGATRON} galaxy.} Each panel depicts the most massive galaxy in the \textit{efficient star formation} simulation and has a side length corresponds to the virial radius of the host halo. Emission line images are scaled to the $\rm [O~{\small III}]~\lambda 5007$ luminosity.}
    \label{fig:hero}
\end{figure*}

\begin{figure*}
    \centering
    \includegraphics[width=\textwidth]{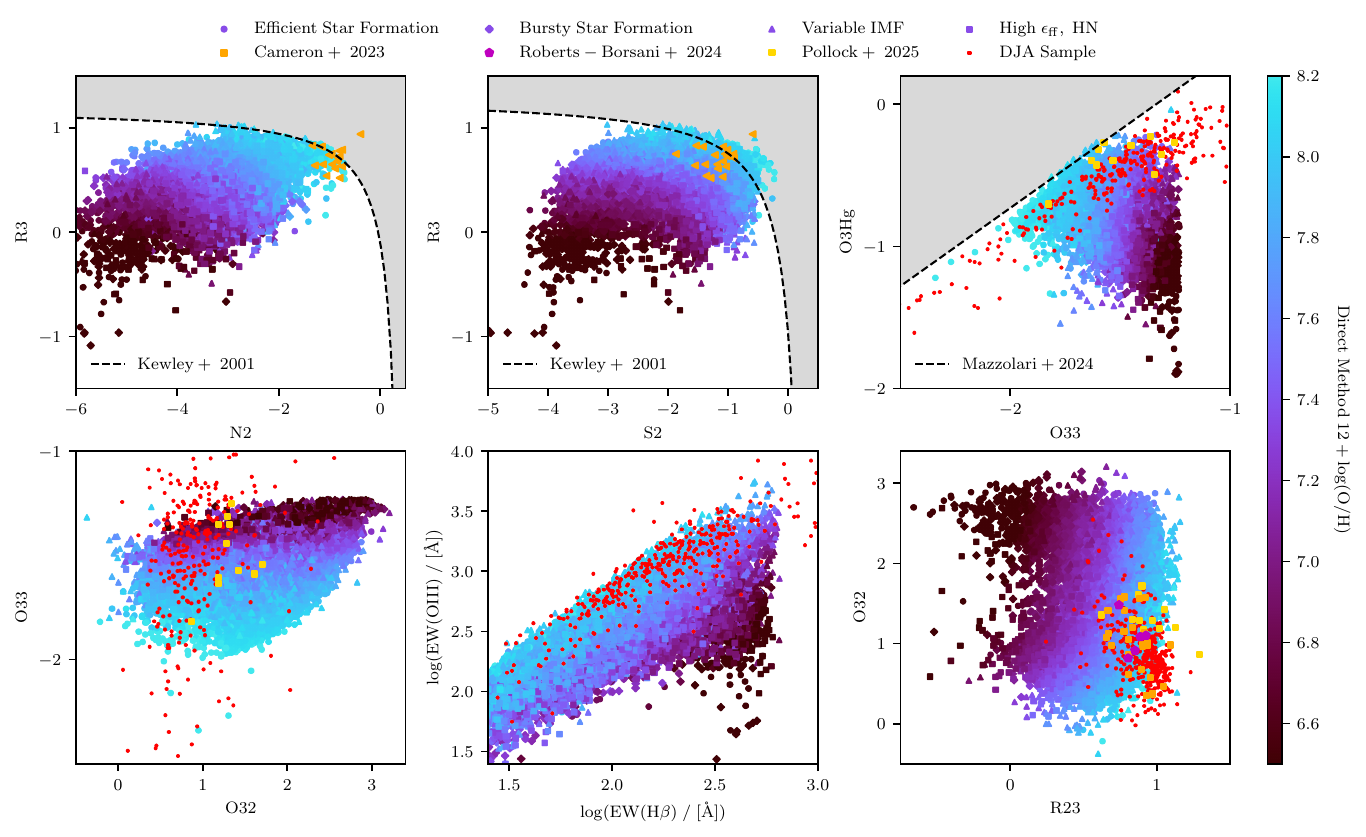}
    \caption{\textbf{Ionizing source and ISM property diagnostics for galaxies across all {\small MEGATRON} simulations.} \textit{Top}: AGN diagnostics including the N2-BPT, S2-VO87, and O33-O3Hg diagrams. `AGN-only' regions are indicated in grey, following the classifications of \protect\cite{Kewley:2001} and \protect\cite{Mazzolari:2024}. \textit{Bottom}: Diagnostics of ISM properties, including the O33-O32 (temperature/ionisation+density), $\rm EW([O~{\small III}])$-$\rm EW(H\beta)$ (source temperature, ionisation), and O32-R23 (ionisation+density/excitation) diagrams. In each case, {\small MEGATRON} points are coloured by their metallicity and we compare to a variety of observational data. Each simulation is included to showcase the spread in parameter space achieved across the models.}
    \label{fig:diagnostics}
\end{figure*}

\noindent Throughout this work, we make extensive use of results from the high-redshift suite of {\small MEGATRON} simulations, described in \citep{Katz:2025b,Katz:2024}. These are high-resolution ($\sim\rm  5~pc$ at redshift $z\sim 8.5$) cosmological simulations of a Milky Way progenitor halo simulated using {\small RAMSES-RTZ}\footnote{This code was forked from the {\small RAMSES} \citep{Teyssier:2002} and {\small RAMSES-RT} \citep{Rosdahl:2013,Rosdahl:2015} codes.} \citep{Katz:2022b} and feature an 81-species non-equilibrium chemistry network including primordial species, metals, and molecules coupled to on-the-fly multi-frequency radiation transport \citep{Katz:2022}. These simulations are ideal to study the physical mechanisms relevant to metallicity diagnostics due to the fact that they make direct predictions for the spectroscopic properties of each galaxy, including: emission lines, the nebular continuum, and stellar continuum. These have been shown to reproduce the spectral diversity \citep{Katz:2025b} and emission line properties \citep{Choustikov:2026} of high-redshift galaxies observed by JWST. Furthermore, {\small MEGATRON} is particularly well-suited to the study of metal-poor galaxies, owing to the self-consistent enrichment physics afforded by detailed star-by-star Population III modelling \citep{Storck:2025} as well as the ability to reproduce the mass-metallicity relation of local ultra-faint dwarf galaxies \citep{Rey:2025} and the properties of high-redshift extreme emission line galaxies (\textcolor{blue}{Quilt et al., \textit{in prep.}}).

While full details are provided in \cite{Katz:2025b,Katz:2024}, we highlight the fact that the high-redshift {\small MEGATRON} suite contains four realizations, each of which use varying sub-grid models for star formation, feedback and evolution. These include:

\begin{itemize}
    \item \textbf{\textcolor{eff_sf}{Efficient Star Formation}: }This `fiducial' simulation has the weakest feedback among the four models, leading to the highest global star formation efficiency. Stellar SEDs follow BPASS \citep{Eldridge:2017,Stanway:2018} assuming a Kroupa IMF \citep{Kroupa:2001} with a maximum mass of $\rm 300~M_{\odot}$.
    \item \textbf{\textcolor{burst_sf}{Bursty Star Formation}: }This model increases the energy per supernova by a constant factor of five compared to the fiducial run. Galaxy stellar masses are more regulated and the star formation histories become significantly burstier. Stellar SEDs follow BPASS \citep{Eldridge:2017,Stanway:2018} assuming a Kroupa IMF with a maximum mass of $\rm 300~M_{\odot}$.
    \item \textbf{\textcolor{variable_imf}{Variable IMF}: }This model uses a variable IMF, where the upper mass slope depends on the local gas density and metallicity \citep{Marks:2012}, with a maximum mass of $\rm 120~M_{\odot}$. Some high mass stars explode as hypernovae, releasing $\sim 10\times$ the energy with commensurate yields \citep{Nomoto:2006}. Stellar SEDs follow Starburst99 \citep{Leitherer:1999}. 
    \item \textbf{\textcolor{high_eff}{High $\epsilon_{\rm ff}$, HN}: }Stars form in lower-density gas with a local efficiency per free-fall time of $100\%$. A subset of massive stars also explode as hypernovae, as for the variable IMF run. Stellar SEDs follow BPASS \citep{Eldridge:2017,Stanway:2018} assuming a Kroupa IMF with a maximum mass of $\rm 300~M_{\odot}$.
\end{itemize}
As each model includes different versions of stellar feedback, the typical ISM of a galaxy in each simulation will also be different, thereby resulting in different emission line ratios \citep{Choustikov:2026}. As a result, while we shall primarily focus on the \SF\ simulation (owing to its success in matching the MZR of observed high-redshift sources, \citealt{Hsiao:2026,Isobe:2026}), we also consider the remaining simulations to better understand the impact of varying stellar physics on strong-line calibrations. Finally, it is important to note that the {\small MEGATRON} simulations do not consider the impact of AGN feedback. As a result, the results presented herein should only be applied to star-forming galaxies.

Given that each simulation follows the non-equilibrium ionisation state of the gas on-the-fly, emission lines become direct predictions. We use the approach of \cite{Choustikov:2026} and compute emission lines and the nebular continuum on a cell-by-cell basis using \texttt{PyNeb} \citep{Luridiana:2015} with atomic data for collisional emission from Version 10 of the \texttt{CHIANTI} database \citep{Dere:1997,Dere:2019,DelZanna:2021}. For cells that contain an unresolved Str{\"o}mgren sphere (see discussion in \citealt{Choustikov:2024}), we use a spherical \texttt{CLOUDY} model \citep{Ferland:2017} based on the local gas conditions and stellar properties. Finally, the stellar continuum for each star particle is computed using the same SED as used in the simulation. As this is a discussion of theoretical strong line metallicity calibrators with a focus on low-metallicity galaxies, we ignore the role of dust. As an example, Figure \ref{fig:hero} shows a compilation of oxygen emission line maps for a pair of merging galaxies in the \OG\ simulation. Each emission line traces gas with different gas properties and is not necessarily co-spatial. The underlying oxygen surface density is shown in the centre panel. 

Overall, across the four simulations, we produce a large library of intrinsic spectra of galaxies at redshift $z\geq8.5$. We further restrict our sample to galaxies with $\rm M_{\rm UV}\leq -15$ and $\rm EW([OIII])\geq25\AA$ in order to mimic the effect of a flux limited survey, at which point we are left with a sample of $\sim 16,000$ galaxies. 

\subsection{Direct Method Metallicities}
\label{sec:DM}

\noindent For each galaxy, we have measured ISM properties and chemical abundances using emission lines ratios (see review by \citealt{Kewley:2019}) and the direct metallicity method \citep{Peimbert:1967} respectively. To accomplish this, we follow an updated version of the procedure described in \cite{Choustikov:2026}. Electron temperature, $T_{\rm [O~{\small III}]}$, is constrained with the $\rm [O~{\small III}]~\lambda4363$ auroral line. We use \texttt{PyNeb} \citep{Luridiana:2015} alongside the same atomic data as described above and an assumed electron density of $n_{\rm e}\sim3000~{\rm cm^{-3}}$ \citep[see discussion in][]{Martinez+2025}. Next, we also compute electron densities, $n_{\rm e,C~{\small III]}}$, using the $\rm C~{\small III}]~\lambda\lambda1908$ doublet, alongside an assumed temperature of $1.5\times10^4~{\rm K}$. From these, we compute $T_{\rm [O~{\small II}]}$ based on an empirical approach informed by Figure 6 of \cite{Choustikov:2026}. For galaxies with $n_{\rm e,C~{\small III]}}>1000~{\rm cm^{-3}}$, we use the empirical relation of \cite{Cataldi:2025}. For all other galaxies, we use Equation 3 of \cite{Cameron:2023}, which has been shown to fit low-density {\small MEGATRON} galaxies well.

The gas-phase oxygen abundance is computed by assuming that the vast majority of oxygen emission is coming from the low and intermediate ionization zones, giving $\rm \frac{O}{H} = \frac{O^+}{H^+} + \frac{O^{++}}{H^+}$ as follows:
\begin{multline}
    \frac{\rm O}{\rm H} = \frac{\epsilon_{\rm H\beta}(T_{\rm [O~{\small II}]},n_{\rm e,C~{\small III}]})}{\epsilon_{\rm [\rm O~{\small II}]}(T_{\rm [O~{\small II}]},n_{\rm e,C~{\small III}]})}\cdot\frac{L([{\rm O~{\small II}}]~\lambda\lambda3726,3728)}{L({\rm H\beta})} \\
    + \frac{\epsilon_{\rm H\beta}(T_{\rm [O~{\small III}]},n_{\rm e,C~{\small III}]})}{\epsilon_{\rm [\rm O~{\small III}]}(T_{\rm [O~{\small III}]},n_{\rm e,C~{\small III}]})}\cdot\frac{L([{\rm O~{\small III}}]~\lambda 5007)}{L({\rm H\beta})}.\\
\end{multline}

We use temperatures from the corresponding ionization zones \citep[e.g.,][]{Berg:2021} but choose to use $n_{\rm e,C~{\small III]}}$ for both as this is more easily detected in the high-redshift Universe and better traces the line emitting gas in systems with considerable collisional de-excitation \citep[see discussion in][]{Choustikov:2026}. 

\section{ISM Properties of MEGATRON Galaxies}
\label{sec:ISM}

\begin{figure*}
    \centering
    \includegraphics[width=\textwidth]{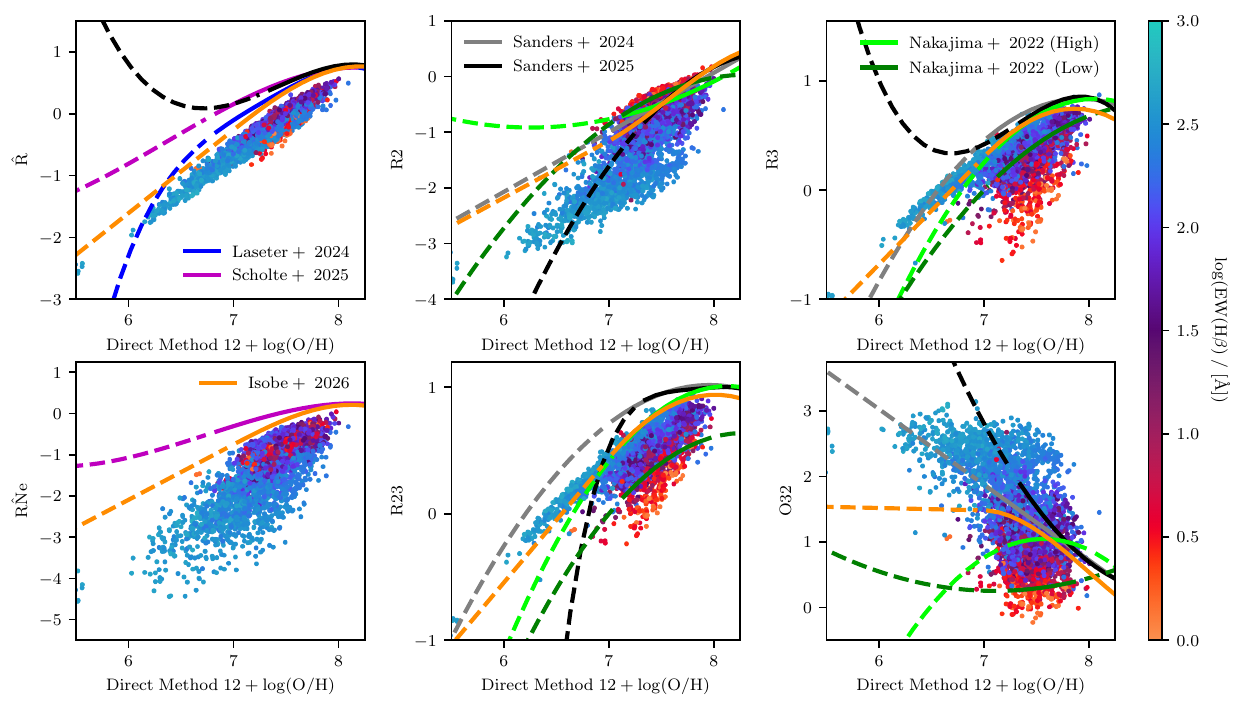}
    \caption{\textbf{Comparison of proposed strong-line calibrations to galaxies in the \SF\ simulation.} We focus on the $\hat{\rm R}, \rm R2, R3, \hat{RNe}, R23$, and $\rm O32$ strong-line ratios for {\small MEGATRON} galaxies in the \SF\ simulation. Furthermore, empirically-derived functions from \protect\cite{Nakajima:2022,Laseter:2024,Sanders:2024,Sanders:2025,Scholte:2025} are shown. {\small MEGATRON} galaxies are coloured by their $\rm H\beta$ equivalent widths, showing a residual trend in virtually all cases.}
    \label{fig:SLC}
\end{figure*}

\noindent Before proceeding to focus on metallicity calibrations, it is instructive to study the ISM properties of {\small MEGATRON} galaxies, building on the extensive discussion of \cite{Choustikov:2026}. Figure~\ref{fig:diagnostics} shows a variety of strong line ISM diagnostics for {\small MEGATRON} galaxies from each simulation, coloured by the gas-phase metallicity measured using the direct method. Furthermore, a comparison to galaxies observed beyond $z\sim6$ \citep{Cameron:2023b,Pollock:2025} is provided alongside the stacks of \cite{Roberts-Borsani:2024}. Finally, a sample of 378 $4\leq z \leq 10$ galaxies assembled from the \texttt{Dawn JWST Archive}\footnote{\href{https://zenodo.org/records/15472354}{https://zenodo.org/records/15472354}} (DJA, \citealt{Heintz:2025,deGraaff:2025,Valentino:2025}) are provided, selected with $\rm [O~{\small III}]~\lambda4363,5007$ signal-to-noise cuts of 5, as well as a Balmer decrement within 10\% of the theoretical value\footnote{Specifically, ISM standard conditions of $T\sim 2\times 10^4~{\rm K}$ and $n_{\rm H}\sim 300~{\rm cm}^{-3}$ were used alongside \texttt{PyNeb} to compute a Balmer decrement of $\rm H\beta/H\gamma=2.10$.} to mitigate the impact of dust. The top row shows a set of ionization source diagnostic diagrams, including the N2-BPT \citep{Baldwin:1981}, S2-VO87 \citep{Veilleux:1987}, and O3Hg-O33 diagrams, where $\rm O3Hg = [O~{\small III}]~\lambda4363/H\gamma$ and $\rm O33 = [O~{\small III}]~\lambda4363/[O~{\small III}]~\lambda5007$ \citep{Mazzolari:2024}. In each case, the AGN-only region is shown in gray (note that AGN are not considered in the {\small MEGATRON} simulations). We find that the N2-BPT and S2-VO87 classifications of \cite{Kewley:2001} misclassify a small number of star-forming galaxies as AGN \citep[e.g.,][]{Cameron:2023b,Maiolino:2024}. In contrast, the O3Hg-O33 classification of \cite{Mazzolari:2024} describes a suitable envelope for {\small MEGATRON} galaxies.

On the bottom of Figure \ref{fig:diagnostics}, we present a set of diagnostic diagrams for ISM conditions. Here, O33 is an indicator of ISM temperature, O32 traces the ionization parameter (and density, \citealt{Martinez+2025}), while R23 is a metallicity/excitation diagnostic (see review of \citealt{Kewley:2019}, see also \citealt{Cameron:2023b,Pollock:2025}). Finally, emission line equivalent widths are included as tracers of the ionization parameter and source temperature, where we account for the nebular continuum (see discussion in \citealt{Katz:2024b}).

We find that {\small MEGATRON} galaxies are able to reproduce most of the observed values well. However, there are several notable exceptions worthy of discussion. First, it is interesting to note that the particularly hot (i.e., with high values of O33) galaxies from \cite{Pollock:2025} are reproduced by a subset of {\small MEGATRON} galaxies with much lower values of O32 than systems with similar metallicities. Such galaxies in {\small MEGATRON} are less affected by collisional de-excitation (owing to lower gas densities). Instead, these objects tend to have marginally older stellar population ages ($\sim 2-3~{\rm Myr}$) suggesting that photoionisation feedback and the first SNe have begun disrupting and heating the ISM of such systems. Furthermore, we find that this region of the O33-O32 diagram is better populated by the \textit{bursty star formation} and \textit{variable IMF} simulations. In particular, such systems in both simulations tend to have bluer UV slopes ($-2.6\lesssim\beta\lesssim-2.5$) and non-negligible LyC escape fractions $\sim 10\%$. This highlights the connections between ISM conditions such as temperature and density and the leakage of ionizing radiation (see discussions in \citealt[][]{Choustikov:2024,Choustikov:2024b,Choustikov:2026b}). Similarly, our DJA sample features a number of galaxies with even hotter ISM temperatures. While this may suggest the need for exotic heating mechanisms \citep[e.g.,][]{Katz:2023b,Cullen:2025}, we note that many of these sources only have marginal detections of the auroral oxygen line.

We highlight that {\small MEGATRON} galaxies are able to reproduce the distribution of oxygen and Balmer equivalent widths. In particular, simulated galaxies match the envelope of observed $\rm EW([O~{\small III}])$ and beginning to show the tail of extreme emission line galaxies (EELGs) that are frequently observed in the high-redshift Universe \citep[e.g.,][]{Boyett:2024,Roberts-Borsani:2024,Tang:2025,Hayes:2025}. Doing so is not a trivial task, as it requires reproducing the complex ionisation structure \citep{Berg:2021} and star formation histories \citep{Katz:2025b} of such systems. Nevertheless, it is clear that more extreme ionising sources (e.g., very massive stars or AGN) may be required to reproduce the most extreme $\rm H\beta$ equivalent widths. The physical conditions of EELGs are discussed further in \textcolor{blue}{Quilt et al., \textit{in prep.}}

\section{The Physics of Strong-Line Metallicity Calibrations}
\label{sec:SLC_physics}

\noindent The goal of the present work is to test the efficacy of standard strong-line metallicity calibrations for low-metallicity galaxies in the high-redshift Universe. To this end, this Section will explore the physics that modifies each diagnostic.

As a primer, Figure \ref{fig:SLC} shows a variety of popular strong-line metallicity diagnostics as a function of direct method metallicities for {\small MEGATRON} galaxies in the \textit{bursty star formation} simulation (which has been shown to reproduce observed MZRs, \citealt{Hsiao:2026,Isobe:2026}) coloured by $\rm H\beta$ equivalent widths. While the direct method is only representative of the `line-weighted' metallicity (as opposed to the `mass-weighted' version, see Appendix B of \citealt{Choustikov:2026}), we choose to use this approach throughout this work in order to compare as directly as possible to observationally-derived calibrations. A compilation of such calibrations is provided for comparison, with extrapolations indicated as dashed lines \citep{Nakajima:2022,Laseter:2024,Sanders:2024,Sanders:2025,Scholte:2025,Isobe:2026}.

We find that published R3 and R23 calibrations serve as good envelopes of high equivalent width galaxies in {\small MEGATRON}. Furthermore, while there are {\small MEGATRON} galaxies that follow the trend for diagnostics using the $\rm O^+$ lines, these tend to have very low $\rm H\beta$ equivalent widths. In contrast, the vast majority of {\small MEGATRON} galaxies undershoot these relationships (except for that of O32), due to the high ISM densities which lead to collisionally de-excited $\rm [O~{\small II}]~\lambda\lambda3727$ emission (\citealt{Martinez+2025}, see also Figure 9 of \citealt{Choustikov:2026}). Similarly, low-$\rm EW(H\beta)$ galaxies in {\small MEGATRON} reproduce the respective \cite{Nakajima:2022} calibrations for the R2, R3, R23, and O32 diagnostics.

Finally, it is clear that extrapolations of the proposed relations are not suitable at low metallicities, despite the fact that many of these diagnostics (e.g. $\hat{\rm R}, \rm R3$ and $\rm R23$) follow very clear trends in this regime. This motivates our goal to build novel strong-line calibrations for the low-metallicity regime.

\subsection{The Impact of Changing ISM Conditions owing to the Cycle of Bursty Star Formation}
\label{sec:bursty_physics}

\begin{figure*}[p!]
    \centering
    \includegraphics[width=0.9\textwidth]{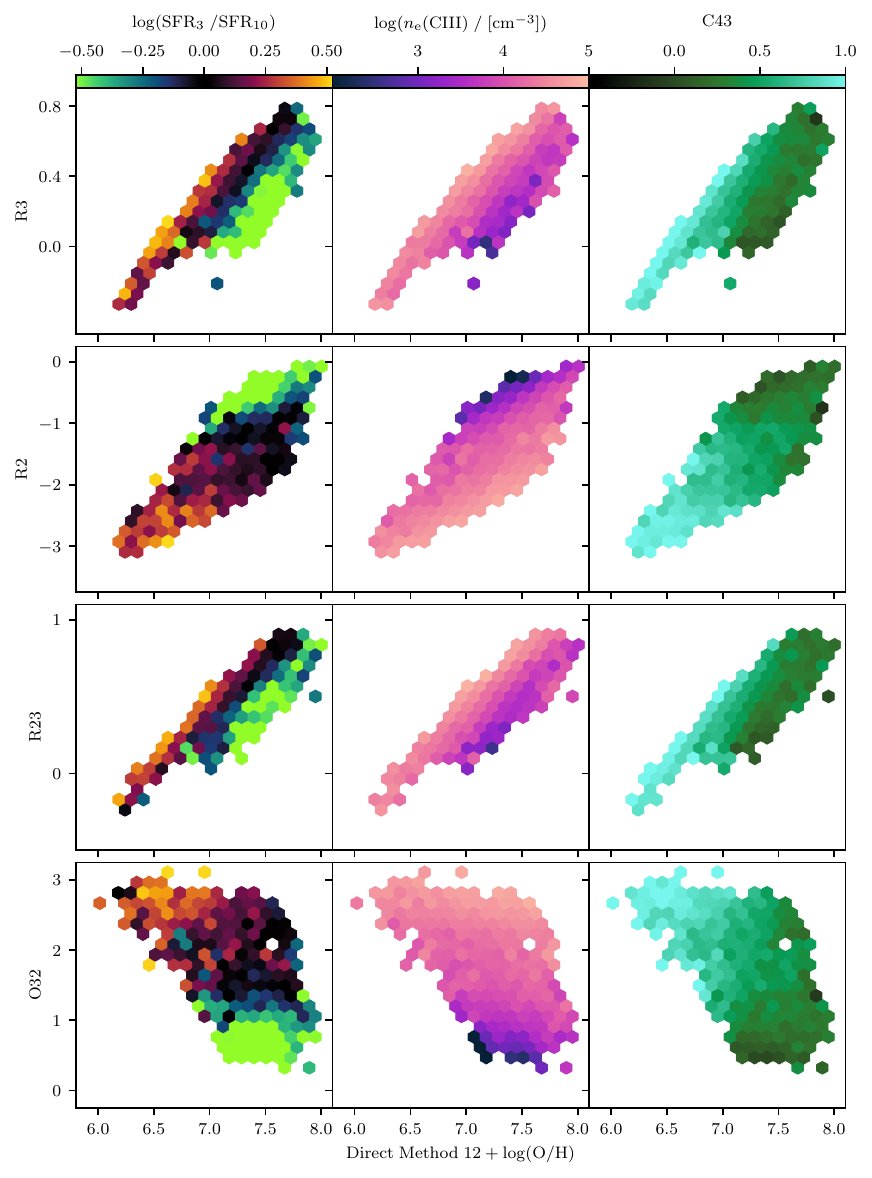}
    \caption{\textbf{SFR burstiness, density, and ionisation parameter drive intrinsic scatter of common strong-line calibrations.} 
    The median burstiness (measured by the $\rm SFR_3/SFR_{10}$ ratio), electron number density (measured by the $\rm C~{\small III}]$ doublet), and ionisation parameter (traced by C43) of galaxies in the \SF\ simulation as a function of line ratio (R3, R2, R23, and O32) and  metallicity. Electron density and ionization parameter drive the intrinsic scatter, related to the burstiness of the underlying stellar population.}
    \label{fig:SLC_physics_1}
\end{figure*}

\begin{figure}
    \centering
    \includegraphics[]{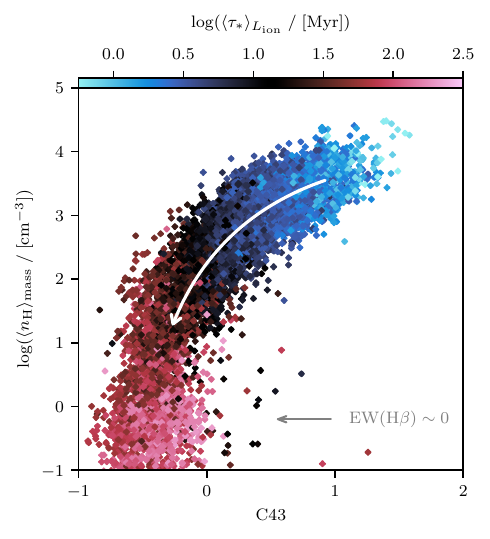}
    \caption{\textbf{Evolution of ISM conditions through a burst.} 
    Mass-weighted average ISM gas density as a function of ionization parameter (traced by $\rm C~{\small IV}~\lambda\lambda1550/C~{\small III}]~\lambda\lambda1908$) of galaxies in the \SF\ simulation. Points are coloured by the ionizing luminosity-weighted mean stellar age, which is indicative of time since starburst. As galaxies move through a burst cycle, various feedback channels lead to an evolution in ISM conditions (indicated by the arrow).}
    \label{fig:nH_C43}
\end{figure}

\begin{figure*}
    \centering
    \includegraphics[width=\textwidth]{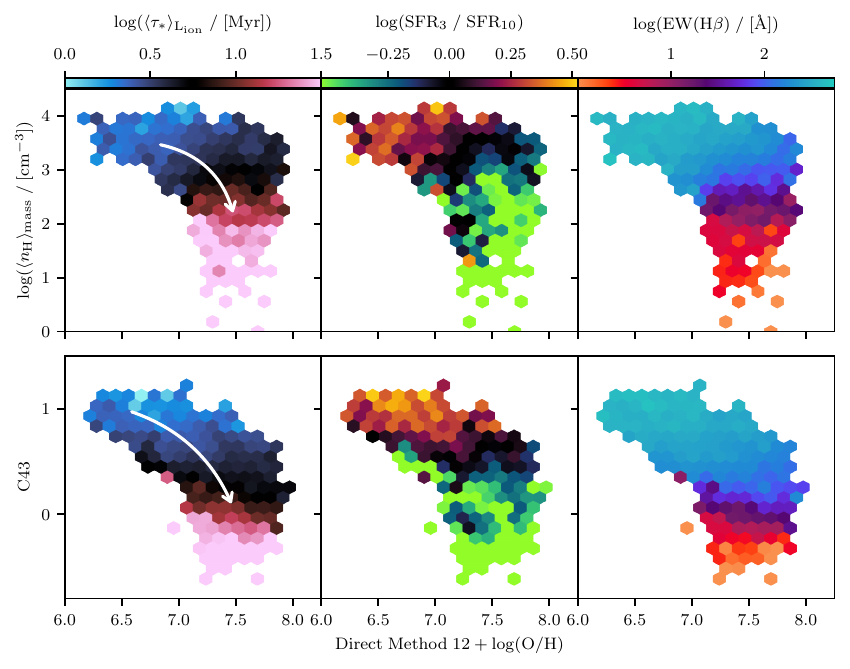}
    \caption{\textbf{Evolution of ISM density, ionization parameter, and metallicity through a star formation burst cycle.} 
    Hydrogen gas density (top, weighted by mass) and ionisation parameter (bottom, traced by C43) as a function of metallicity coloured by the ionizing luminosity-weighted stellar age (left), $\rm SFR_3/SFR_{10}$ (centre), and H$\beta$ equivalent widths (right). Recent bursts of star formation with high $\rm H\beta$ equivalent widths have not yet cleared the ISM, leading to high densities and ionisation parameters. In contrast after $\sim 3~{\rm Myr}$, density and C43 decrease while metallicity increases following effective feedback (indicated by an arrow). This state is marked by low Balmer equivalent widths and no signs of SFR burstiness.}
    \label{fig:ne_C43_burst}
\end{figure*}

\noindent Changes to star-formation and feedback physics are expected to impact the temperature-density structure of the ISM \citep[e.g.,][]{Choustikov:2026}. In turn, this leads to changes in all observed emission line ratios. Necessarily, this will also have an impact on the strong line ratios considered above, which must be quantified before we proceed. A complementary discussion can be found in \cite{Hirschmann:2023b}, who also investigated differences in some of these calibrations for galaxies that are dominated by star-formation, AGN, post-asymptotic-giant-branch stars, and fast radiative shocks respectively. Similarly, the impact of modified stellar physics (most notably, rotation) on several of these strong-line ratios is explored in \cite{Newman:2026}. Furthermore, \cite{Vijayan:2026} discussed the systematic impact of various ISM properties on strong line calibrations. Finally, \cite{Vijayan:2025} and \cite{Cornejo-Cardenas:2025} have explored the impact of dust geometry on the interpretability of strong-line ratios in a metallicity context. While this is a vital effect to consider when analysing massive star-forming galaxies, we re-iterate that the discussion below is designed to be applicable to low-mass, low-metallicity systems exclusively that are expected to have low dust-to-gas mass ratios \citep{Popping:2017,Kannan:2025}. Nevertheless, the possible presence of a dust law with a shallow slope in low-metallicity systems with different grain-size distributions may complicate this issue \citep{McKinney:2025,Markov:2025,Markov:2025b}. We leave such discussions to future simulations incorporating more detailed dust modelling \citep[e.g.,][]{Rodriguez-Montero:2026}.

\noindent Figure \ref{fig:SLC_physics_1} explores the underlying dependence of R3, R2, R23, and O32 on the burstiness of recent star formation (using the $\rm SFR_3/SFR_{10}$ ratio), inferred electron number density (from $\rm C~{\small III}]~\lambda\lambda1908$), and ionisation parameter (in the form of C43) for galaxies in the \SF\ simulation. We find that both the electron number density and ionization parameter drive intrinsic scatter in all of these relations, with galaxies at all metallicities undergoing strong starbursts featuring high gas densities and ionization parameters. For R2 and O32, this manifests largely as a renormalisation factor, owing to the low critical density of the $\rm [O~{\small II}]~\lambda\lambda 3727$ doublet (see discussion in \citealt{Martinez+2025}). This physics also explains why we do not see a strong gradient between O32 and C43, given the fact that the former is not only a tracer of ionization parameter in this regime (see Figure 10 of \citealt{Choustikov:2026}). In contrast, while the connection between the strength of $\rm [O~{\small III}]~\lambda5007$ and ionization parameter is clear, the influence of $n_{\rm e}({\rm CIII})$ on R3 and R23 is harder to intuit. Below, we shall explain that this is caused by the changing state of the ISM as a function of bursty star formation in low-metallicity environments \citep[e.g.,][]{Katz:2025b,McClymont:2025}.

Figure \ref{fig:nH_C43} shows the mass-weighted average hydrogen gas density (within $25\%$ of the virial radius) of galaxies in the \SF\ simulation as a function of C43, coloured by the ionizing luminosity-weighted mean stellar age ($\tau_*$, a proxy of time since starburst, see discussion in \citealt{Choustikov:2026b}). We find that galaxies follow a clean track in this space. Extremely young starbursts ($\tau_* \lesssim1~\rm Myr$) feature very high ISM densities of $n_{\rm H}\sim10^4~{\rm cm^{-3}}$ illuminated by hard ionizing spectra (analogous to the conditions of extreme emission-line galaxies at high redshift, \citealt{Boyett:2024}; \textcolor{blue}{Quilt et al., \textit{in prep.}}). As pre-SNe feedback (e.g., radiation) couples to the ISM, the gas density and ionization parameter begin to decrease slowly, until SNe begin to explode after $\sim 3.5~{\rm Myr}$. At this point, the ionization parameter (now powered by less-massive, longer-lived stars) decreases more slowly while the gas density plummets, following the rapid clearing of the dense ISM \citep{Choustikov:2026b} and leading to weak line emission. If the feedback is particularly effective, this can lead to the complete depletion of cold gas, leading to a mini-quenched state by ejective regulation \citep{Attard:2026}. Intrinsic scatter in the R3 ratio at a fixed metallicity is therefore driven by the stochastic nature of star formation, with normalisation set by the phase of ongoing star formation. 

It is however important to note that while SNe can clear the dense ISM (through feedback) and reduce the observed ionization parameter, they will also inject metals into the ISM for future cycles of star formation (e.g., \citealt{Nicholls:2017,Kobayashi:2023}, though some will be lost due to enriched outflows, \citealt{Peeples:2011,Zahid:2014,Maiolino:2019}). Figure \ref{fig:ne_C43_burst} develops this idea by investigating the time evolution of gas density and ionization parameter within the ISM as a function of observed metallicity through the cycle of star formation. Specifically, we provide the mass-weighted hydrogen gas density (top) and C43 (bottom) as a function of direct metallicity, coloured by the ionizing luminosity-weighted mean stellar age (left), $\rm SFR_3/SFR_{10}$ (centre), and H$\beta$ equivalent width (right) for galaxies in the \SF\ simulation. As discussed above, we find that galaxies undergoing extreme short-term bursts of star formation tend to feature systematically higher gas densities, ionization parameters, lower metallicities ($\sim 1\%~Z_{\odot}$), and large Balmer equivalent widths (consistent with observed galaxies that feature Balmer jumps, \citealt{Cameron:2024,Katz:2024b}). In contrast, galaxies that recently experienced a burst (i.e., $2-3~\rm Myr$ ago) have slightly lower gas densities, lower ionization parameters, and higher metallicities, driven by the impact of early stellar feedback such as due to radiation. Finally, once effective SNe have begun to clear the ISM (i.e., after $3-10~\rm Myr$, where we highlight that this timescale is sensitive to the exact feedback channel and is typically longer for low-metallicity stellar populations, \citealt{Jecmen:2023}), metallicity increases and the density drops dramatically while star formation ceases. These quenched systems feature lower R3 and R23 ratios, higher metallicities (caused by recent enrichment) and lower gas densities (owing to the coupling of stellar feedback). As a result, we suggest that the observed residual trend previously attributed to Balmer equivalent width (e.g., \citealt{Nakajima:2022}, see also Figure \ref{fig:SLC}) is secondary, instead driven by evolving ISM conditions as a consequence of bursty star formation.

Previously, it has been suggested that the duty-cycle of bursty star formation may be responsible for observed $\rm H\alpha$ and UV galaxy sizes and morphologies \citep{McClymont:2025b,Wang:2026,Baker:2026}, with the respective surface brightness profiles indicative of the influence of effective feedback \citep{Choustikov:2024b}. Combining these models with our present findings, we expect that ISM conditions would evolve significantly alongside observed galaxy morphology. This would help to explain the apparent dichotomy between galaxy size and UV-line equivalent widths observed among UV-bright high-redshift galaxies \citep[e.g.,][]{Harikane:2025b,Naidu:2025}, in particular providing evidence for the natural occurrence of extreme ISM conditions observed in galaxies with strong UV emission lines \citep[e.g.,][]{Topping:2024,Berg:2026}. Nevertheless, we leave the investigation of galaxy sizes and morphologies in {\small MEGATRON} to future work, acknowledging that morphology is itself highly dependent on feedback physics \citep{Bhagwat:2024}.

\subsection{The Impact of Star-formation and Feedback Physics on Strong-Line Calibrations}
\label{sec:standard_SLC}

\begin{figure*}
    \centering
    \includegraphics[width=\textwidth]{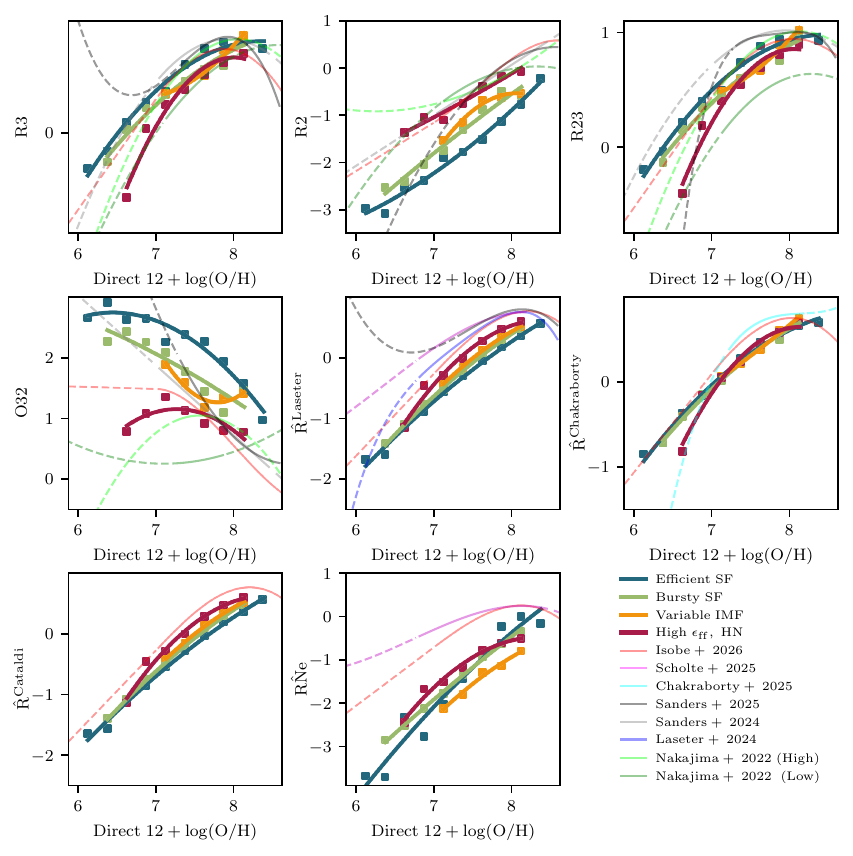}
    \caption{\textbf{Strong-line metallicity calibrations derived from each {\small MEGATRON} simulation.} 
    Quadratic calibrations for each strong-line ratio measured for metallicity stacks of {\small MEGATRON} galaxies following Equation \ref{eq:SLC} with coefficients provided in Table \protect\ref{tab:SLC_quadratics}. A number of observationally-derived calibrations are provided for comparison.}
    \label{fig:Standard_calibrations}
\end{figure*}

\begin{figure*}
    \centering
    \includegraphics[width=\textwidth]{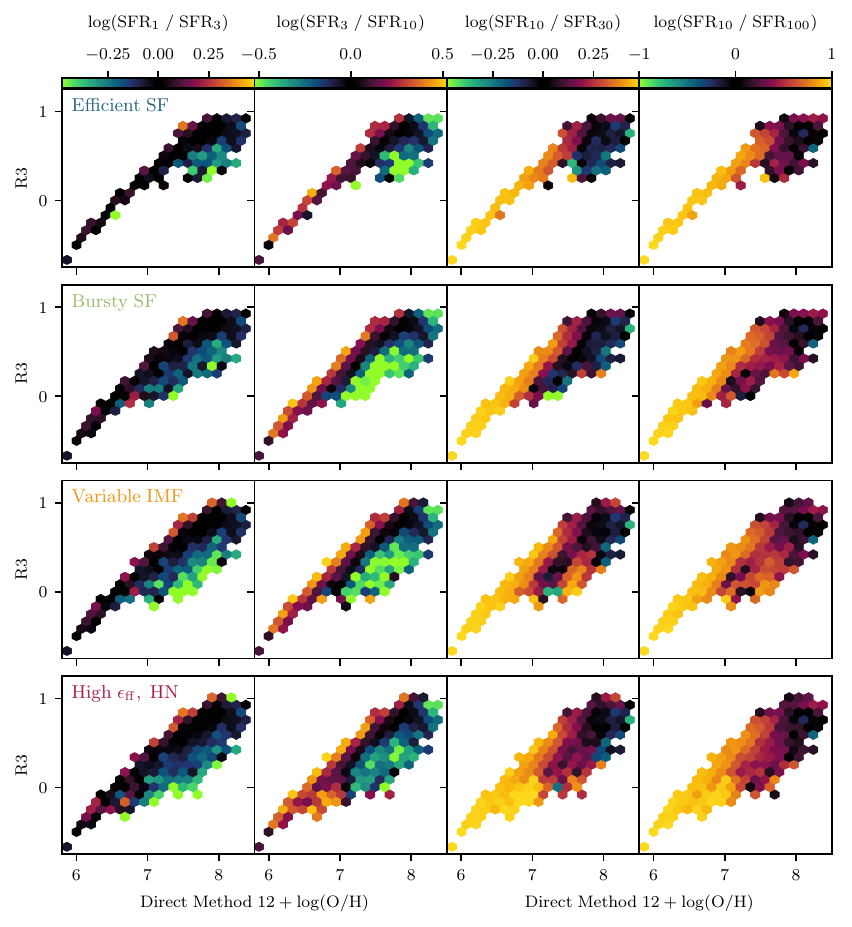}
    \caption{\textbf{Scatter in the R3-metallicity relation driven by various timescales of SFR burstiness.} 
    Median burstiness (measured across various timescales) of galaxies in each {\small MEGATRON} simulation for the R3 metallicity calibration. Across all simulations, galaxies appear more bursty when measured on long timescales, though intrinsic scatter in the R3 calibration is most sensitive to burstiness on timescales shorter than $\sim 10~\rm Myr$, with precise sensitivity dependent on the simulation and assumed star-formation/feedback physics in question.}
    \label{fig:R3_sfh_scatter_all}
\end{figure*}

\noindent Now that we have established the underlying physics that can modify strong-line metallicity calibrations, we proceed to explore how these relations are affected by star formation and feedback physics. To do this, we build new calibrations for each of the ratios considered thus far. The procedure is as follows. For each simulation, we measure direct metallicities (see Section \ref{sec:DM}), considering all galaxies with $\rm M_{\rm UV}\leq -17$ and $\rm EW(H\beta)>50\AA$ (to produce an observationally-comparable sample). Second, we stack our measurements and compute the median for each metallicity bin. Finally, we fit a quadratic to the stacked values, using the following function:

\begin{equation}
\label{eq:SLC}
    {\rm Index} = \sum_n c_n^{\rm j} x^n,\;\;\;x = 12 + \log({\rm O/H}) - 7,
\end{equation}
We choose to repeat this process for each simulation individually (producing distinct $c_n^j$ for each simulation $j$, provided in Table \ref{tab:SLC_quadratics}) rather than to create one joint fit. By doing so, we can ascertain the uncertainty due to star-formation/feedback assumptions. Nevertheless, we suggest that the \textit{bursty star formation} simulation should be considered as the fiducial case, due to the fact that this simulation reproduces the normalisation and slope of the mass-metallicity relation of observed low-mass galaxies \citep{Choustikov:2026,Hsiao:2026,Isobe:2026}. Finally, as the goal of the present exercise is to build calibrations for low-metallicity galaxies, we do not attempt to constrain the position or strength of the turnover in any such relations \citep[e.g.,][]{Pena-Guerrero:2012,Lewis:2026}. While it is possible to do so by leveraging low-redshift samples (see the approach in \citealt{Isobe:2026}), we choose to focus on the low-metallicity branch and leave such discussions to future work.

Figure \ref{fig:Standard_calibrations} shows the resultant strong-line metallicity calibrations for R3, R2, R23, O32, $\rm \hat{R}^{\rm Laseter}$, $\rm \hat{R}^{\rm Chakraborty}$, $\rm \hat{R}^{\rm Cataldi}$, and $\rm \hat{RNe}$ for each simulation. Furthermore, we provide a number of recent calibrations designed for use in high-redshift galaxies \citep{Nakajima:2022,Laseter:2024,Sanders:2024,Sanders:2025,Chakraborty:2025,Scholte:2025,Isobe:2026}. Here, differences between each simulation become immediately noticeable. As has been established, simulations produce calibrations associated with their unique ISM conditions (see also discussion in \citealt{Choustikov:2026}). However, it is also important to note that each simulation also produces star formation histories with varying characteristic degrees of burstiness (\textcolor{blue}{Fakiolas et al., \textit{in prep.}}). Interestingly, we find that the \OG\ simulation recovers the observed slopes and normalisations for R3 and R23, especially those of \cite{Isobe:2026}. This is perhaps unsurprising, given that \cite{Isobe:2026} enforced a gradient using \texttt{CLOUDY} models run with \texttt{BPASS} \citep{Eldridge:2017,Stanway:2018}, consistent with the ionizing SEDs used in this simulation. Meanwhile, the other three simulations produce systematically different normalisations for R3 and R23, though with the \SF\ simulation producing a similar gradient at the low-metallicity end. In contrast, the low-density \ISM\ simulation agrees with observed calibrations for R2 and O32, owing in part to the fact that $\rm [O~{\small II}]$ is typically detected in low-density systems. The \IMF\ simulation falls between these extremes and frequently produces convex relations. This is tied to the fact that the variable IMF used is largely density-dependent \citep{Marks:2012}, significantly modifying star-formation and feedback (including enrichment, e.g., \citealt{Nomoto:2006}) between lower and higher metallicity galaxies.

\begin{figure}
    \includegraphics[]{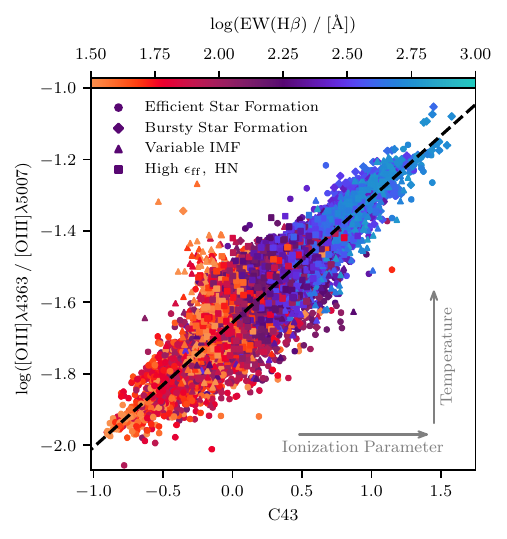}
    \caption{\textbf{ISM temperature and ionisation parameter.} 
    Temperature and ionisation-sensitive line ratios for galaxies with $\rm M_{\rm UV}\leq -15$ in all four {\small MEGATRON} simulations, coloured by $\rm H\beta$ equivalent width. These quantities form a tight trend which is robust to star-formation/feedback physics, as highlighted  by the fitted relation provided by Equation \ref{eq:c43_o33_fit}, shown in black. Balmer equivalent widths can further identify populations of galaxies along this relation.}
    \label{fig:O33_C43}
\end{figure}

\begin{figure*}
    \centering
    \hspace{-1.5cm}
    \includegraphics[width=0.9\textwidth]{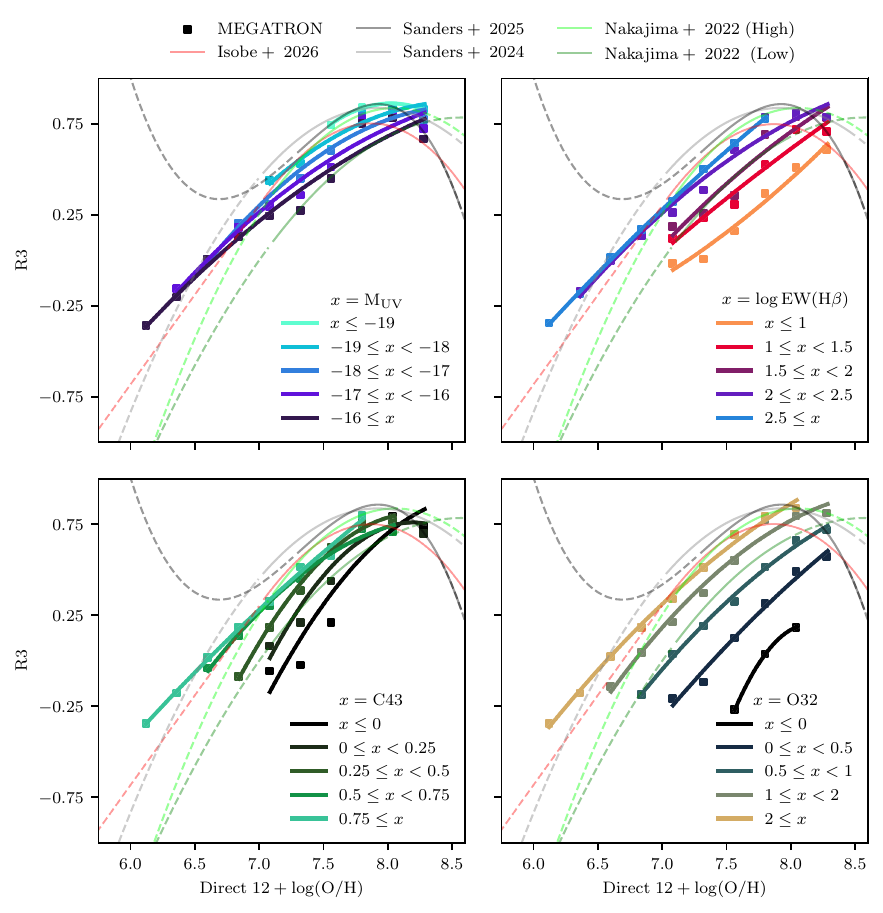}
    \caption{\textbf{The impact of galaxy selection on R3-based metallicity calibrations.} 
    Each panel shows a variety of R3-metallicity calibrations computed for galaxies across all {\small MEGATRON} simulations using selection functions based on: $\rm M_{\rm UV}$, $\rm EW(H\beta)$, C43, and O32. Strong-line calibrations will be systematically modified by using biased galaxy samples.}
    \label{fig:R3_selection_effects}
\end{figure*}

Next, we focus on the behaviour of $\rm \hat{R}$-style diagnostics, as first introduced by \citealt{Laseter:2024}. These were defined as a rotation in the $\rm R2-R3-O/H$ space about $\rm O/H$
in an attempt to minimise scatter. At this stage, many have been proposed, differing in the samples used to derive them. In this work, we focus on the observationally-derived functional forms \citep{Laseter:2024,Cataldi:2025,Chakraborty:2025}. As expected, we find that all three of these functional forms show considerably less scatter than traditional strong-line calibrations. Interestingly, we find that the calibration of \cite{Chakraborty:2025} shows the most agreement among the four {\small MEGATRON} simulations, potentially owing to the reduced dependence on R2. Finally, we find that the proposed $\hat{\rm RNe}$ calibration of \cite{Scholte:2025} deviates significantly from literature relations, notably featuring a significantly steeper gradient at all metallicities. One reason for this, is due to the fact that this strong-line ratio encodes an underlying dependence on the $\rm Ne/O$ abundance ratio. While both are alpha elements and should therefore trace one another (see discussions in \citealt{Stanton:2025,Arellano-Cordova:2024}), we find that this is not always the case in {\small MEGATRON}. In the \textit{variable IMF} and \textit{high $\epsilon_{\rm ff}$} simulations, the inclusion of hypernovae lead to a significant departure from solar Ne/O abundance patterns (as preferentially less neon is injected, \citealt{Nomoto:2006}). Nevertheless, all four simulations show this pattern. We leave this to future work, but highlight that recent observations suggest a possible departure from the solar value as a function of redshift due to the presence of massive stars \citep{Isobe:2023b}.

While the impact of star formation and feedback physics on the ISM and produced emission lines has been discussed before (\citealt{Choustikov:2026,Katz:2025b,Katz:2024}; \textcolor{blue}{Matsumoto et al., \textit{in prep.}}), the present discussion motivates us to investigate differences in the typical star formation histories of each simulation. To do this, Figure \ref{fig:R3_sfh_scatter_all} shows the R3 calibration for galaxies in each individual simulation (rows) with $\rm M_{\rm UV}\leq-15$ and $\rm EW(H\beta)>25~\AA$, coloured by SFR burstiness measured across various timescales ($\rm SFR_1/SFR_3$, $\rm SFR_3/SFR_{10}$, $\rm SFR_{10}/SFR_{30}$, $\rm SFR_{10}/SFR_{100}$, columns). We note that by cutting on emission line equivalent width, the majority of mini-quenched and permanently-quenched systems are not considered (see discussion in \citealt{Attard:2026}). Focusing first on the \SF\ simulation, we find that galaxies in {\small MEGATRON} tend to be young, having formed the majority of their mass in the last $30~\rm Myr$ (indicated by saturated values of $\rm SFR_{10}/SFR_{100}$). In contrast, there is significantly more variability across shorter timescales, owing to the bursty nature of star formation (see also discussions in \citealt{McClymont:2025,Simmonds:2025,Bevins:2026}; \textcolor{blue}{Fakiolas et al., \textit{in prep.}}). Next, comparing within columns, we find that each simulation produces a different amount of intrinsic scatter, with different dependencies on burstiness timescale. For example, the \IMF\ simulation produces significantly more galaxies that have quenched within the last $\sim1~\rm Myr$. This is driven by the fact that the typical star formation histories of galaxies in each simulation are fundamentally different, quantified by the number of peaks, their prominence, and their full width at half maximum (\textcolor{blue}{Fakiolas et al., \textit{in prep.}})  In particular, we note that the \OG\ simulation shows significantly less scatter at metallicities of $12 + \log({\rm O/H})\sim 7$ than the other runs, consistent with the fact that galaxies in this simulation have smooth, extended star formation histories. Similarly, both the \IMF\ and \ISM\ simulations feature more intrinsic scatter at a fixed metallicity. This is driven by the fact that these simulations both feature HNe, which are more energetic and explode earlier than typical SNe \citep{Nomoto:2006}, thereby causing bursty star formation to proceed on a shorter timescale than even the \SF\ simulation. 

\begin{figure*}
    \centering
    \includegraphics[width=\textwidth]{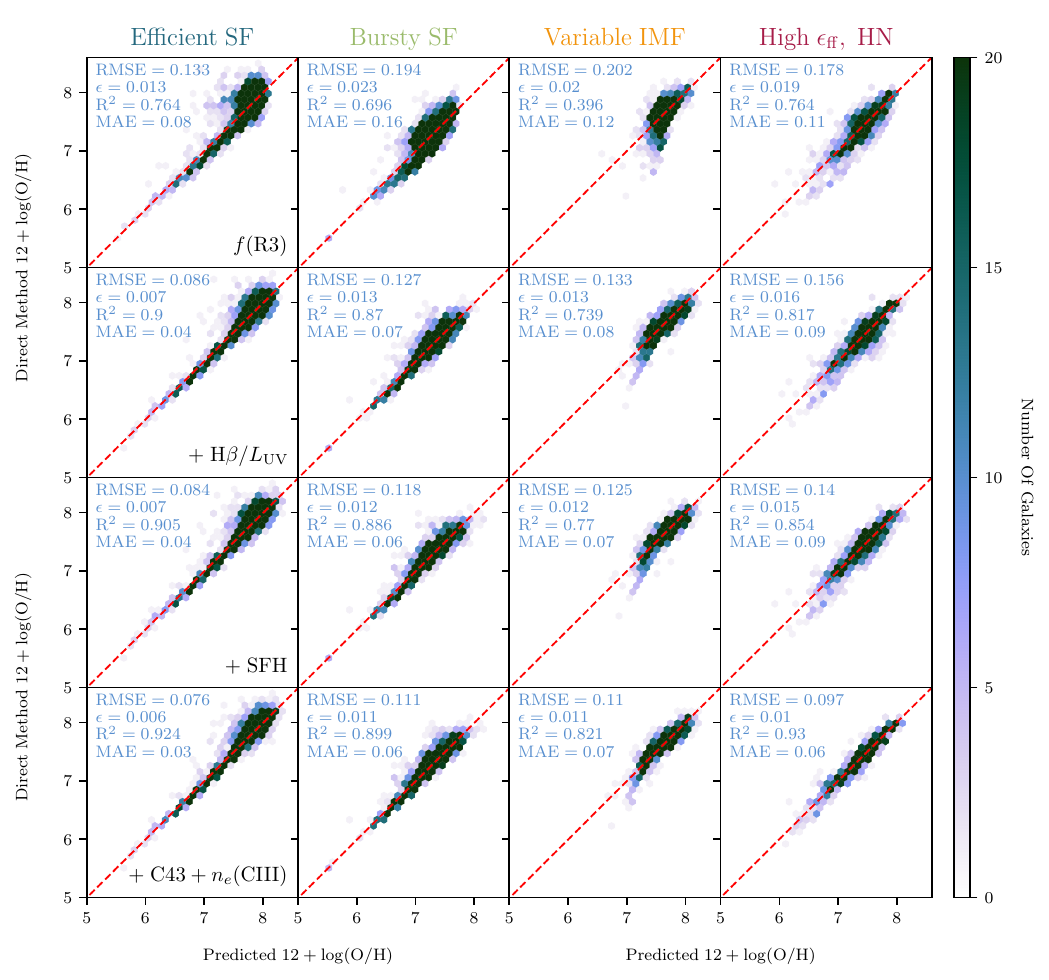}
    \caption{\textbf{Tests of models featuring progressively more information about the recent SFH and ISM.} 
    A series of recovery tests (true vs. predicted) for strong-line ratio (R3) based models for the metallicity of galaxies. Each model features progressively more information, introducing ${\rm H\beta}/L_{\rm UV}$, information about the recent star formation history ($\rm SFR_{3}/SFR_{10}$, $\rm SFR_{10}/SFR_{30}$, and $\rm SFR_{30}/SFR_{100}$), as well as observable properties of ISM conditions such as ionization parameter (C43) and electron density ($n_e({\rm CIII})$). Models are trained and tested on galaxies with $\rm M_{\rm UV}\leq-15$ and $\rm EW(H\beta)>50$\AA\ from a single simulation, with coefficients provided in Table \ref{tab:R3_recal}. A variety of scatter measurements are provided, including the root mean square error (RMSE), mean relative error ($\epsilon$), coefficient of determination ($\rm R^2$), and median absolute error (MAE). Metallicity predictions can be significantly improved by including $\rm H\beta/L_{\rm UV}$ (the fiducial model), as well as information about the recent star formation history and ISM conditions. The fiducial model (trained on the \SF\ simulation) further generalises well, producing an RMSE of 0.177 dex and median absolute error of $0.07\,\rm dex$ when tested on galaxies with $-15<\rm M_{\rm UV}<-10$ and $\rm EW(H\beta)>10\,$\AA\ (with well-sampled metallicities down to $12 + \log({\rm O/H})\sim5.4$), compared to the R3-only model which yields $\rm RMSE=0.308\,\rm dex$ and $\rm MAE=0.13\,\rm dex$.}
    \label{fig:R3_SFH_recal}
\end{figure*}

Finally, we highlight that nearly all of the ionisation parameter trends discussed above are mirrored by the ISM temperature. Given the inherent value of understanding the temperature of the ISM (as this unlocks the direct method), Figure \ref{fig:O33_C43} shows the temperature-sensitive $\rm [O~{\small III}]~\lambda 4363 / [O~{\small III}]~\lambda 5007$ ratio as a function of C43 for galaxies in each {\small MEGATRON} simulation, as coloured by $\rm EW(H\beta)$. We find a remarkably strong relation between the two, which importantly is found to be mostly robust to differences in the star-formation/feedback physics assumed. This finding further explains the known $\rm EW(H\beta)$ residual first discussed by \cite{Nakajima:2022}. While the equivalent width of Balmer lines does not inherently encode the temperature of the gas, it does indicate where on the temperature/ionisation parameter sequence a population of galaxies lies. For this reason, we suggest that reliable indicators of the ionisation parameter (e.g., C43, Ar43, or N43, \citealt{Martinez+2025}) contain useful information about the oxygen content of low-metallicity galaxies that are typically dominated by highly-ionised gas \citep[e.g.,][]{Berg:2021}. We further provide a fit to this relation of the form:
\begin{equation}
    \label{eq:c43_o33_fit}
    \log\bigg{(} \frac{\rm [O~{\small III}]~\lambda4363}{\rm [O~{\small III}]~\lambda5007}\bigg{)} = -1.657 + 0.349\log\bigg{(} \frac{\rm C~{\small IV}~\lambda\lambda1550}{\rm C~{\small III}]~\lambda\lambda1908}\bigg{)},
\end{equation}
which is also shown on Figure \ref{fig:O33_C43} as a black dashed line and fits the data well, with a root mean squared error of 0.06 dex. We further note that the relation between C43 and $\rm N43=N~{\small IV}]~\lambda\lambda1486/N~{\small III}~\lambda\lambda1750$\footnote{Specifically, we refer to the quintuplet around $\rm 1750\AA$} is effectively linear (see Appendix \ref{app:C43_N43}), implying that the relation is primarily connecting the temperature of the ISM to the ionization parameter of the high ionization zone. Moreover, this means that the two ratios can be used interchangeably in typical ISM conditions.

\subsection{The Impact of Sample Selection on Strong-Line Calibrations}
\label{sec:bias}

\noindent \cite{Nakajima:2022} used a large sample of extremely metal poor galaxies (EMPGs) alongside stacked spectra of SDSS galaxies to show that strong-line metallicity measurements would be significantly improved by the use of Balmer equivalent widths. This was attributed to the connection between $\rm EW(H\beta)$ and ISM ionization state. While the results of Section \ref{sec:bursty_physics} agree with this conclusion, it is important to highlight that this underlying dependence can have an inverse effect. Namely, \textit{calibrations derived from a biased galaxy sample will be inherently biased based on the typical ISM conditions of the sample}. We now aim to explore this effect further.

Figure \ref{fig:R3_selection_effects} shows the impact of various sample selection criteria on the measured strong-line calibration, focusing by way of example on R3. To do so, we repeat the exercise described in Section \ref{sec:standard_SLC}, using a variety of sub-samples. Each panel shows the resulting calibrations for different cuts in $\rm M_{\rm UV}$, $\rm EW(H\beta)$, C43, and O32 respectively. With the exception of the $\rm M_{\rm UV}$ panel, we also apply the usual cut of $\rm M_{\rm UV}\leq -15$ globally. Importantly, we do not apply any global cuts based on Balmer equivalent width. Finally, we include galaxies from all {\small MEGATRON} simulations.

We find that $\rm M_{\rm UV}$ cuts are able to change the shape and normalisation of the inferred calibration, particularly at metallicities beyond $12 + \log({\rm O/H})\gtrsim7$. There is also some tentative evidence that these selections may modify the position of the turnover, though our simulated sample is insufficient to explore this in depth. Beyond $\rm M_{\rm UV}<-17$, the low-metallicity end does not significantly change as the sample becomes dominated by the large number of low-mass halos that must have an extremely dense star-forming ISM in order to scatter into the sample owing to the shape of the UV luminosity function \citep[e.g.,][]{Donnan:2023,Whitler:2025,McLeod:2026}. Next, we find that cuts in $\rm EW(H\beta)$ reproduce the findings of \cite{Nakajima:2022} very well, albeit with a shallower slope at low metallicities (where the \citealt{Nakajima:2022} fits require extrapolation). Selections on burstiness (e.g., $\rm SFR_{10}/SFR_{100}>1$) were also found to have similar impacts on the calibrations, albeit to a lesser degree. This reinforces the explanation that the duty-cycle of bursty star formation mediates much of the physics behind strong-line calibrations.

Next, we investigate the impact of calibrations on galaxies of a given ionization parameter. To do this, we first cut on C43 and find that doing so will particularly modify the normalisation of the calibration. This is in strong agreement with the findings of Section \ref{sec:bursty_physics}. Building on this, we explore the impact of selections based on O32. As this is both a tracer of ionisation parameter and density (see discussions in \citealt{Martinez+2025,Choustikov:2026}), we expect such selections to have a significant impact. The bottom-right panel of Figure \ref{fig:R3_selection_effects} shows that this can have a dramatic effect. Naively, this result suggests that different calibrations should be presented for galaxies with differing values of O32. More importantly, it highlights the fact that calibrations based on samples with robust $\rm [O~{\small II}]~\lambda\lambda 3727$ should be applied \textit{carefully} to EMPG candidates with $\rm [O~{\small II}]$ non-detections, especially in systems without a robust continuum detection. This is due to the fact that a lack of $\rm [O~{\small II}]$ could be because of a high ionisation parameter, a dense ISM, a lack of oxygen, or strong dust attenuation. We advocate that one of the best approaches available in such instances is to jointly constrain detected emission lines with continuum estimates (e.g. based on photometry, though this brings other difficulties, \citealt{Trussler:2026b}).

\subsection{Novel Metallicity Calibrations Built to Leverage Properties of the Recent SFH}
\label{sec:R3_sfh}

\begin{figure*}
    \centering
    \includegraphics{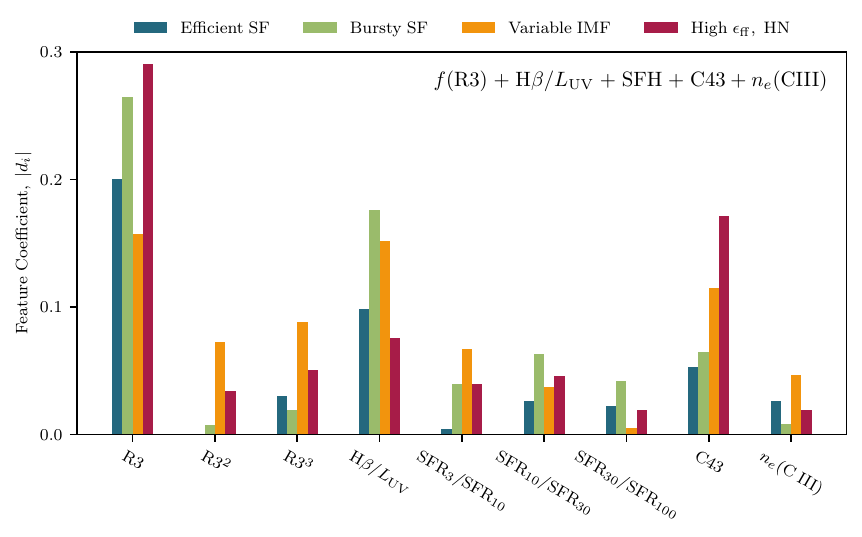}
    \caption{\textbf{Regression Model coefficients as trained on simulations with different star-formation/feedback physics.} 
    Absolute magnitudes of all feature coefficients for the models presented in the bottom row of Figure \ref{fig:R3_SFH_recal} as trained on each {\small MEGATRON} simulation. In general, R3, ${\rm H\beta}/L_{\rm UV}$, and C43 provide the most information, followed by the shape of the recent star formation history. Interestingly, simulations with different star-formation/feedback models rely on each feature in different ways, owing to differences in the structure of their ISM and the burstiness of typical star formation histories.}
    \label{fig:R3_cal_bars}
\end{figure*}

\noindent Given that intrinsic scatter in strong-line metallicity calibrations is driven by ISM conditions mediated by the cycle of bursty star formation, we now proceed to develop new calibrations. To better interpret the models, we build calibrations progressively, adding new features iteratively. By doing so, we can quantify how much information is being added by each additional parameter. Generally, we train a generalised linear model of the form:

\begin{equation}
\label{eq:GLM}
12 + \log({\rm O/H}) = \langle 12 + \log({\rm O/H})\rangle + \sum_n^{\rm features} d_n\cdot \frac{p_n - \overline{p}_n}{\sigma_{p_n}},
\end{equation}

over a vector of features given by $x_n$, where $\langle 12 + \log({\rm O/H})\rangle$ is the average metallicity in each training set, known as the intercept (provided for each simulation in Table \ref{tab:R3_recal}). In each case, we first standardise the feature using the mean ($\overline{p}_n$) and standard deviation ($\sigma_{p_n}$) of the relevant parameter. Furthermore, we leverage L1 regularization to minimise the number of needed parameters. While more complex approaches (such as simulation based inference, \citealt{Choustikov:2025,Harvey:2026}) can improve the accuracy and utility of such models, this approach is designed to be inherently interpretable (see e.g., Section 4.3 of \citealt{Choustikov:2024}). To train the models, we use a test-train split of 20\%/80\% for each simulation considered. We choose to train models on each simulation independently to further quantify the impact of star-formation/feedback physics on the model parameters. Furthermore, model generalisability is tested in Appendix \ref{app:model_generalisability}. All parameter means, standard deviations, and coefficients are provided in Table \ref{tab:R3_recal}. To add further measures of the goodness-of-fit of each model, we also provide the root mean squared error (RMSE), mean relative error ($\epsilon$), and the coefficient of determination ($\rm R^2$), defined as follows:
\begin{equation}
    \label{eq:rmse}
    {\rm RMSE} = \sqrt{\frac{1}{N}\sum_i^N(y_i - x_i)^2},\\
\end{equation}
\begin{equation}
\label{eq:epsilon}
    \epsilon = \frac{1}{N}\sum_i^N\frac{|y_i - x_i|}{y_i},
\end{equation}
\begin{equation}
    \label{eq:r2}
    {\rm R}^2 = 1 - \frac{\sum_i^N (y_i - x_i)^2}{\sum_i^N (y_i - \overline{y})^2},
\end{equation}
for $N$ simulated galaxies with predicted ($x_i$) and true ($y_i$) metallicities. While the RMSE and $\epsilon$ measure the accuracy of the model (lower is better in both cases), ${\rm R}^2$ measures both the precision and accuracy of the model (high is better). Finally, we also include the median absolute error (MAE), which reports the typical uncertainty of each model in dex. The combination of all four should serve for a cohesive test of model performance.

Figure \ref{fig:R3_SFH_recal} shows the results of this exercise, where we progressively add R3 (considering a cubic of the form $f({\rm R3}) = a{\rm R3} + b{\rm R3}^2 + c{\rm R3}^3$), ${\rm H\beta}/L_{\rm UV}$, SFH properties ($\rm SFR_3/SFR_{10}$, $\rm SFR_{10}/SFR_{30}$, and $\rm SFR_{30}/SFR_{100}$), and ISM properties (C43 and $n_e({\rm CIII})$) as features. We note that the following discussion should be considered alongside the $d_i$ coefficients provided in Table \ref{tab:R3_recal} and displayed in Figure \ref{fig:R3_cal_bars} as these represent feature importance. Here, R3 is our fiducial metallicity diagnostic (chosen to be maximally applicable to EMPGs), ${\rm H\beta}/L_{\rm UV}$ is an established phenomenological tracer of burstiness \citep[e.g.,][\textcolor{blue}{Fakiolas et al., \textit{in prep.}}]{Weisz:2012,Sparre:2017,McClymont:2025}, SFR ratios are included to describe the shape of the recent SFH, while C43 and $n_e({\rm CIII})$ are used as they trace the state of the ISM which ultimately drives intrinsic scatter in the calibration. These features have also been chosen to make such models applicable to observed EMPG candidates. First, ${\rm H\beta}/L_{\rm UV}$ is the most feasible additional property for the majority of EMPG candidates (for which R3 is available), requiring only additional rest-UV photometry. This is our most directly applicable, primary model. Secondly, SFH properties can be constrained through multi-band photometric SED fitting (e.g., \citealt{Leja:2019,Iyer:2019,Katz:2024b,Witten:2025}, see review by \citealt{Iyer:2025}). We acknowledge that the UV carbon lines are much more faint and therefore difficult to detect. Instead, C43 and $n_e({\rm CIII})$ are included to quantify how much information about gas-phase oxygen abundances is missing when R3 and the SFH alone are considered. Finally, We suggest that models based on the \SF\ simulation should be considered fiducial, while models based on the other simulations can be used to constrain the theoretical uncertainty\footnote{It is important to highlight that these models should not be used for galaxies hosting known AGN, given the notable difference in ionizing SED \citep[e.g.,][]{Kubota:2018,Wilkins:2025}.}.

In general, we find that adding information about the recent burstiness of the galaxy successfully increases the accuracy of metallicity inference. In particular, adding ${\rm H\beta}/L_{\rm UV}$ reduces the RMSE by $0.02-0.07$ dex compared to a model based on R3 alone, providing a useful tool to better constrain the gas-phase metallicity of EMPGs. While the train/test-set of galaxies shown in Figure \ref{fig:R3_SFH_recal} only includes galaxies with $\rm M_{\rm UV}\leq-15$ and $\rm EW(H\beta)\ge 50\,$\AA, we report that the fiducial model ($f({\rm R3})+ {\rm H\beta}/L_{\rm UV}$ trained on the \SF\ simulation) tested on out-of-fold galaxies with $\rm -15< M_{\rm UV} < -10$ and $\rm EW(H\beta)\ge 10\,$\AA\ (well-sampled to line-weighted metallicities as low as $12 + \log({\rm O/H})\sim5.4$) still performs very well, yielding scatter measurements\footnote{When computing these statistics, we intentionally ignore galaxies dominated by Population III stars. While a small number of such systems can feature oxygen emission due to self-enrichment (see discussion in \citealt{Storck:2025}), the majority do not and therefore heavily bias the relation.} of $\rm RMSE = 0.177$, $\epsilon = 0.017$, and $\rm R^2 = 0.70$. Under these conditions, the model produces a median absolute error of $\sim 0.07\,\rm dex$. In contrast, the model based on R3 alone performs significantly worse than on the original test-set, yielding measurements of $\rm RMSE = 0.308$, $\epsilon = 0.029$, and $\rm R^2 = 0.13$, with a median absolute error of $\sim 0.13\,\rm dex$. This further reinforces the strength of our proposed metallicity diagnostic in the regime of ultra-low metallicity galaxies.

Furthermore, granular information about the recent SFH further improves the precision of the model by $\sim 0.01$ dex for simulations that feature more bursty star formation histories (\textcolor{blue}{Fakiolas et al., \textit{in prep.}}). Moreover, we note that additional constraints on the shape of the continuum such as the UV continuum slope as well as measurements of the Balmer jump (if present) can further improve metallicity constraints (\citealt{Hayes:2025}, see also discussion in \citealt{Katz:2024b}). Ultimately, we find that including direct information about the physical conditions of the ISM produces the most accurate model overall. Interestingly, we note that models trained on the \IMF\ simulation generally perform the worst, owing to the fact that this simulation features star formation histories that vary on even shorter timescales (see Appendix \ref{app:model_generalisability}) for a discussion of model generalisability.

Focusing now on Figure \ref{fig:R3_cal_bars}, we find that identical models trained on simulations with different star-formation/feedback physics rely on each quantity differently. In all cases, R3, ${\rm H\beta}/L_{\rm UV}$, and C43 appear to provide consistently the most information content, with $n_e({\rm CIII})$ being degenerate with a combination of the other parameters (see also Figure \ref{fig:nH_C43}). Focusing now on parameters which describe the shape of the recent star formation history, we find that metallicities in the \IMF\ simulation are best encoded by the presence of a recent burst (i.e., in the last $\sim 3~\rm Myr$). In contrast, metallicities in the \SF\ and \ISM\ simulations are most sensitive to bursts in the last $\sim 3-10~\rm Myr$, while the \OG\ simulation is more sensitive on longer timescales of $\sim 30~\rm Myr$. All of this is consistent with the typical star formation histories of each simulation (\citealt{Katz:2025b}, \textcolor{blue}{Fakiolas et al., \textit{in prep.}}).

Ultimately, this exercise has highlighted the fact that accurate metallicity measurements in metal-poor galaxies are reliant on an understanding of which phase the given galaxy inhabits during a starburst cycle.

\section{Conclusions}
\label{sec:conclusions}

\noindent Constraining the gas-phase metallicity of high-redshift galaxies is crucial to understanding the enrichment history and baryonic cycle of the early Universe. However, as auroral line detections are comparatively rare in UV-faint systems, the use of strong-line calibrations becomes vital. Typically derived from lower-redshift observations, the use of such calibrations relies on the assumption that they remain applicable for high-redshift galaxies. Furthermore, when used to constrain the metallicity of extremely metal-poor galaxies (EMPGs), calibrations must typically be extrapolated, owing to the very low number of detected auroral lines (allowing for the direct method to be used) in metal-poor galaxies below $5\%~Z_{\odot}$.

To address this challenge, we use synthetic observations of galaxies from {\small MEGATRON} \citep{Katz:2025b,Cadiou:2025,Rey:2025}, a suite of high-resolution cosmological-zoom simulations with on-the-fly radiative transfer coupled to a detailed ISM model featuring non-equilibrium thermochemistry and variations to star-formation/feedback physics, designed to capture the multi-phase nature of the high-redshift ISM \citep[e.g.,][]{Choustikov:2026}. We explore the underlying physics that drives intrinsic scatter in popular calibration indices (e.g., $\rm R3 = [O~{\small III}]~\lambda5007/H\beta$), before providing novel calibrations that leverage information about the recent star formation history. Our results include:
\begin{itemize}
    \item \textbf{{\small MEGATRON} galaxies reproduce the ISM properties of star-forming high-redshift galaxies}. This includes a wide range of $\rm O33 = \rm [O~{\small III}]~\lambda5007/[O~{\small III}]~\lambda4363$ and $\rm O32 = [O~{\small III}]~\lambda5007/[O~{\small II}]~\lambda\lambda3727$ ratios as well as high $\rm [O~{\small III}]$ equivalent widths indicative of extreme emission line galaxies.

    \item \textbf{ISM density and ionization parameter drive intrinsic scatter in strong-line metallicity calibrations.} At a fixed metallicity, indices such as $\rm R3$ increase alongside each of these ISM parameters. We find a linear relationship between $\rm [O~{\small III}]~\lambda4363/[O~{\small III}]~\lambda5007$ and $\rm C43 = C~{\small IV}~\lambda\lambda1550/C~{\small III}]~\lambda\lambda1908$ that is robust to changes in feedback physics. This implies that the ionization parameter tracing the high-ionization phase carries useful information about the ambient temperature of star-forming regions. This is further reinforced by Balmer equivalent width (EW) measurements, which are als indicative of ISM density (\textcolor{blue}{Quilt et al., \textit{in prep.}}). A strong linear relation between C43 and $\rm N43 = N~{\small IV}]~\lambda\lambda1483/N~{\small III}~\lambda\lambda1750$ implies that both contain similar information about the ISM and therefore either can be used for such calibrations.

    \item \textbf{ISM properties produce scatter as a direct consequence of the cycle of bursty star formation in the early Universe.} Immediately after a burst, low-mass UV-bright galaxies are extremely dense, hot, and frequently nebular dominated. After effective feedback begins to clear the ISM, densities drop and metallicities increase, accompanied by lower temperatures and ionization parameters. This cycle reproduces observed trends between strong-line calibrations and Balmer EWs \citep{Nakajima:2022}. Indices that include $\rm [O~{\small II}]~\lambda\lambda3727$ (e.g., R2 and O32) are more strongly affected, due to the impact of collisional de-excitation.

    \item \textbf{We provide a number of recalibrations for literature relations for $12 + \log({\rm O/H})\geq 6$.} These are noticeably different for each simulation, owing to differences in the multi-phase ISM and characteristic star formation histories of each simulation as a function of star-formation/feedback physics. The \OG\ and \SF\ simulations reproduce recent observational calibrations for R3 and R23 \citep[e.g.,][]{Isobe:2026}, while the \textit{high $\epsilon_{\rm ff}$, HN} better agrees with observed R2 and O32 relations.

    \item \textbf{Metallicity Calibrations derived from observed samples can be strongly biased based on the typical ISM conditions of the calibration sample.} We find that samples selected by cuts in $\rm M_{\rm UV}$, $\rm EW(H\beta)$, C43, and O32 all produce different calibrations. For example, a R3-metallicity calibration based on a population of galaxies selected to have high signal-to-noise $\rm [O~{\small II}]$ will predict higher metallicities for low-mass galaxies.
        
    \item \textbf{We propose a new metallicity diagnostic which combines $\rm R3$ and $\rm H\beta/L_{\rm UV}$ to account for scatter driven by bursty star formation.} Models constructed with these two quantities feature reduced scatter and error in metallicity estimates as compared to traditional R3-based calibrations, without requiring expensive observational follow-up. Furthermore, when the fiducial model (trained on the \SF\ simulation) is tested on an unseen set of galaxies with $-15< \rm M_{\rm UV} < -10$ and $\rm EW(H\beta)>10\;$\AA\ (well sampled to metallicities of $\sim0.05\%$ of solar), the model generalises well and yields a median absolute error (MAE) of $\sim 0.07\,\rm dex$, compared to the R3-only model which produces a MAE of $\rm \sim0.13\,\rm dex$ with more scatter. As an extension, the shape of the recent star formation history derived by SED-fitting and ISM properties such as C43 and $n_e({\rm CIII})$ can both further improve the accuracy of the model.

\end{itemize}

More work is required to extend this analysis to include calibration turnovers as well as the physics of high-mass galaxies (most notably including the importance of dust and AGN). Nevertheless, this work highlights the need for simulations like {\small MEGATRON} to interpret the physics behind state-of-the-art observations of the multi-phase ISM of high-redshift galaxies.

%%%%%%%% OTHER %%%%%%%%%%%%
\vspace{0.3cm}

\section*{Data Availability}

\noindent The data employed in this manuscript will be shared upon reasonable request to the corresponding author.

\section*{Acknowledgments}

\noindent NC acknowledges support from the Kavli Institute for Cosmology, Cambridge and the Kavli Foundation. YI acknowledges support by the Science and Technology Facilities Council (STFC), by the ERC through Advanced Grant 695671 ``QUENCH'', and by the UKRI Frontier Research grant RISEandFALL. MPR acknowledges support from the UK Research and Innovation Science and Technology Facilities Council (STFC) grant UKRI/4103. KM acknowledges financial support from the Flemish Fund for Scientific Research (FWO-Vlaanderen) through grant 12AJQ26N.

\small{MEGATRON} made extensive use of the dp016, dp265, dp373, and dp379 projects on the DiRAC ecosystem. This work was performed using the DiRAC Data Intensive service at Leicester, operated by the University of Leicester IT Services, which forms part of the STFC DiRAC HPC Facility (www.dirac.ac.uk). The equipment was funded by BEIS capital funding via STFC capital grants ST/K000373/1 and ST/R002363/1 and STFC DiRAC Operations grant ST/R001014/1. This work used the DiRAC@Durham facility managed by the Institute for Computational Cosmology on behalf of the STFC DiRAC HPC Facility (www.dirac.ac.uk). The equipment was funded by BEIS capital funding via STFC capital grants ST/P002293/1, ST/R002371/1 and ST/S002502/1, Durham University and STFC operations grant ST/R000832/1. This work was performed using resources provided by the Cambridge Service for Data Driven Discovery (CSD3) operated by the University of Cambridge Research Computing Service (www.csd3.cam.ac.uk), provided by Dell EMC and Intel using Tier-2 funding from the Engineering and Physical Sciences Research Council (capital grant EP/T022159/1), and DiRAC funding from the Science and Technology Facilities Council (www.dirac.ac.uk). DiRAC is part of the National e-Infrastructure. The authors thank Jonathan Patterson for smoothly running the Glamdring Cluster hosted by the University of Oxford, where part of the data processing was performed. The authors also acknowledge financial support from Oriel College’s Research Fund. The material in this manuscript is based upon work supported by NASA under award No. 80NSSC25K7009.

The authors thank Romain Teyssier and Leo Michel-Dansac for both developing and open-sourcing {\small RAMSES} and {\small RASCAS}, respectively. We thank the developers and maintainers of \textsc{pynbody} (\citealt{Pontzen2013}), \textsc{yt} (\citealt{Turk2011}), \textsc{genetIC} (\citealt{Stopyra2021}), \textsc{NumPy} (\citealt{vanderWalt2011, Harris2020}), \textsc{SciPy} (\citealt{Virtanen2020}), \textsc{jupyter} (\citealt{Ragan-Kelley2014}), \textsc{matplotlib} (\citealt{Hunter2007}), \textsc{cmasher} (\citealt{van-der-Velden:2020}), \textsc{pandas} (\citealt{reback2020pandas,mckinney-proc-scipy-2010}), the Astrophysics Data Service, and the arXiv pre-print repository for providing open-source software and services that were used extensively in this work.

\bibliographystyle{mn2e}
\bibliography{references}

\begin{table*}[t!]
    \centering
    \caption{Coefficients for our strong-line metallicity calibrations (using Equation \protect\ref{eq:SLC}) for each index. A separate calibration is provided for each individual simulation.}
    \vspace{0.25cm}
    \begin{tabular}{lcccccccccccc}
          Simulation & \multicolumn{3}{c}{\textbf{\textcolor{eff_sf}{Efficient SF}}} & \multicolumn{3}{c}{\textbf{\textcolor{burst_sf}{Bursty SF}}} & \multicolumn{3}{c}{\textbf{\textcolor{variable_imf}{Variable IMF}}} & \multicolumn{3}{c}{\textbf{\textcolor{high_eff}{High $\epsilon_{\rm ff}$, HN}}} \\
          \hline\hline
          Index & $c_0$ & $c_1$ & $c_2$ & $c_0$ & $c_1$ & $c_2$ & $c_0$ & $c_1$ & $c_2$ & $c_0$ & $c_1$ & $c_2$ \\
          \hline
          R3 & 0.376 & 0.650 & -0.241 & 0.250 & 0.640 & -0.149 & 0.324 & 0.164 & 0.297 & 0.061 & 1.221 & -0.614 \\
          R2 & -2.222 & 1.133 & 0.195 & -1.802 & 1.317 & -0.067 & -1.847 & 2.469 & -1.165 & -1.044 & 0.872 & 0.050 \\
          R23 & 0.497 & 0.654 & -0.222 & 0.385 & 0.653 & -0.149 & 0.450 & 0.253 & 0.237 & 0.218 & 1.203 & -0.570 \\
          O32 & 2.598 & -0.483 & -0.435 & 2.053 & -0.677 & -0.082 & 2.172 & -2.305 & 1.462 & 1.106 & 0.349 & -0.664 \\
          $\rm \hat{R}^{\rm Laseter}$ & -0.714 & 1.104 & -0.120 & -0.627 & 1.182 & -0.162 & -0.583 & 1.305 & -0.287 & -0.437 & 1.485 & -0.516 \\
          $\rm \hat{R}^{\rm Chakraborty}$ & -0.032 & 0.841 & -0.201 & -0.079 & 0.864 & -0.158 & -0.015 & 0.605 & 0.081 & -0.128 & 1.354 & -0.592 \\
          $\rm \hat{R}^{\rm Cataldi}$ & -0.691 & 1.093 & -0.122 & -0.609 & 1.169 & -0.161 & -0.564 & 1.280 & -0.275 & -0.426 & 1.476 & -0.517 \\
          $\rm \hat{RNe}$ & -2.083 & 1.899 & -0.194 & -1.914 & 1.520 & -0.074 & -2.351 & 1.781 & -0.368 & -1.639 & 1.704 & -0.623 \\
         \hline\hline
    \end{tabular}
    \label{tab:SLC_quadratics}
\end{table*}

\begin{table*}
    \centering
    \caption{Means, standard deviations, and coefficients for novel metallicity calibrations (using Equation \protect\ref{eq:GLM}) as presented in Figures \ref{fig:R3_SFH_recal} and \ref{fig:R3_cal_bars}. A separate calibration is provided for each individual simulation. The intercept for each simulation is given by: $\langle 12 + \log({\rm O/H})\rangle_{\rm Efficient\;SF} = 7.82$, $\langle 12 + \log({\rm O/H})\rangle_{\rm Bursty\;SF} = 7.23$, $\langle 12 + \log({\rm O/H})\rangle_{\rm Variable\;IMF} = 7.62$, $\langle 12 + \log({\rm O/H})\rangle_{{\rm High}\;\epsilon_{\rm ff},\;{\rm HN}} = 7.39$.}
    \vspace{0.25cm}
    \begin{tabular}{lccc|ccc|ccc|ccc}
           \multicolumn{13}{c}{$\underline{f({\rm R3})}$}\vspace{0.2cm}\\
           & \multicolumn{3}{c}{\textbf{\textcolor{eff_sf}{Efficient SF}}} & \multicolumn{3}{c}{\textbf{\textcolor{burst_sf}{Bursty SF}}} & \multicolumn{3}{c}{\textbf{\textcolor{variable_imf}{Variable IMF}}} & \multicolumn{3}{c}{\textbf{\textcolor{high_eff}{High $\epsilon_{\rm ff}$, HN}}} \\
          \hline\hline
           Feature & $\overline{p}_i$ & $\sigma_{p_i}$ & $d_i$ & $\overline{p}_i$ & $\sigma_{p_i}$ & $d_i$ & 
           $\overline{p}_i$ & $\sigma_{p_i}$ & $d_i$ & $\overline{p}_i$ & $\sigma_{p_i}$ & $d_i$ \\
           \hline 
             $\rm R3$ & $0.738$ & $0.156$ & $0.229$ & $0.316$ & $0.221$ & $0.346$ & $0.510$ & $0.246$ & $0.191$ & $0.272$ & $0.241$ & $0.370$ \\
             $\rm R3^2$ & $0.570$ & $0.150$ & $0.0231$ & $0.149$ & $0.141$ & $-0.0213$ & $0.321$ & $0.238$ & $-0.243$ & $0.132$ & $0.142$ & $-0.0234$ \\
             $\rm R3^3$ & $0.442$ & $0.145$ & $-0.0141$ & $0.0688$ & $0.108$ & $-0.0482$ & $0.219$ & $0.222$ & $0.222$ & $0.0629$ & $0.103$ & $-0.0386$ \\
         \hline\hline
    \end{tabular}

    \vspace{0.5cm}
    \begin{tabular}{lccc|ccc|ccc|ccc}
           \multicolumn{13}{c}{$\underline{f({\rm R3}) \;+ \;{\rm H\beta}/L_{\rm UV}}$}\vspace{0.2cm}\\
           & \multicolumn{3}{c}{\textbf{\textcolor{eff_sf}{Efficient SF}}} & \multicolumn{3}{c}{\textbf{\textcolor{burst_sf}{Bursty SF}}} & \multicolumn{3}{c}{\textbf{\textcolor{variable_imf}{Variable IMF}}} & \multicolumn{3}{c}{\textbf{\textcolor{high_eff}{High $\epsilon_{\rm ff}$, HN}}} \\
          \hline\hline
           Feature & $\overline{p}_i$ & $\sigma_{p_i}$ & $d_i$ & $\overline{p}_i$ & $\sigma_{p_i}$ & $d_i$ & 
           $\overline{p}_i$ & $\sigma_{p_i}$ & $d_i$ & $\overline{p}_i$ & $\sigma_{p_i}$ & $d_i$ \\
           \hline 
            $\rm R3$ & $0.738$ & $0.156$ & $0.21$ & $0.316$ & $0.221$ & $0.272$ & $0.510$ & $0.246$ & $0.115$ & $0.272$ & $0.241$ & $0.283$ \\
$\rm R3^2$ & $0.57$ & $0.15$ & $0.00216$ & $0.149$ & $0.141$ & $-0.00491$ & $0.321$ & $0.238$ & $-0.0131$ & $0.132$ & $0.142$ & $-0.0106$ \\
$\rm R3^3$ & $0.442$ & $0.145$ & $-0.0370$ & $0.0688$ & $0.108$ & $-0.0137$ & $0.219$ & $0.222$ & $0.0839$ & $0.0629$ & $0.103$ & $0.00$ \\
${\rm H\beta}/L_{\rm UV}$ & $13.5$ & $0.158$ & $-0.119$ & $13.6$ & $0.237$ & $-0.150$ & $13.5$ & $0.295$ & $-0.151$ & $13.5$ & $0.222$ & $-0.100$ \\
         \hline\hline
    \end{tabular}

    \vspace{0.5cm}
    \begin{tabular}{lccc|ccc|ccc|ccc}
           \multicolumn{13}{c}{$\underline{f({\rm R3}) \;+ \;{\rm H\beta}/L_{\rm UV}\;+\;{\rm SFH}}$}\vspace{0.2cm}\\
           & \multicolumn{3}{c}{\textbf{\textcolor{eff_sf}{Efficient SF}}} & \multicolumn{3}{c}{\textbf{\textcolor{burst_sf}{Bursty SF}}} & \multicolumn{3}{c}{\textbf{\textcolor{variable_imf}{Variable IMF}}} & \multicolumn{3}{c}{\textbf{\textcolor{high_eff}{High $\epsilon_{\rm ff}$, HN}}} \\
          \hline\hline
           Feature & $\overline{p}_i$ & $\sigma_{p_i}$ & $d_i$ & $\overline{p}_i$ & $\sigma_{p_i}$ & $d_i$ & 
           $\overline{p}_i$ & $\sigma_{p_i}$ & $d_i$ & $\overline{p}_i$ & $\sigma_{p_i}$ & $d_i$ \\
           \hline 
            $\rm R3$ & $0.738$ & $0.156$ & $0.213$ & $0.316$ & $0.221$ & $0.274$ & $0.510$ & $0.246$ & $0.133$ & $0.272$ & $0.241$ & $0.255$ \\
$\rm R3^2$ & $0.57$ & $0.15$ & $0.00898$ & $0.149$ & $0.141$ & $-0.00226$ & $0.321$ & $0.238$ & $-0.0572$ & $0.132$ & $0.142$ & $-0.0211$ \\
$\rm R3^3$ & $0.442$ & $0.145$ & $-0.0431$ & $0.0688$ & $0.108$ & $-0.0128$ & $0.219$ & $0.222$ & $0.0988$ & $0.063$ & $0.103$ & $0.0155$ \\
${\rm H\beta}/L_{\rm UV}$ & $13.5$ & $0.158$ & $-0.148$ & $13.6$ & $0.237$ & $-0.203$ & $13.5$ & $0.295$ & $-0.195$ & $13.5$ & $0.222$ & $-0.0557$ \\
$\rm SFR_{3}/SFR_{10}$ & $-0.00834$ & $0.172$ & $0.0000410$ & $-0.128$ & $0.472$ & $0.0145$ & $0.0468$ & $0.394$ & $0.0575$ & $-0.0552$ & $0.455$ & $-0.0195$ \\
$\rm SFR_{10}/SFR_{30}$ & $0.0435$ & $0.178$ & $0.0279$ & $0.168$ & $0.313$ & $0.0541$ & $0.217$ & $0.265$ & $0.0159$ & $0.206$ & $0.301$ & $-0.0528$ \\
$\rm SFR_{30}/SFR_{100}$ & $0.184$ & $0.235$ & $0.0161$ & $0.372$ & $0.264$ & $0.0406$ & $0.238$ & $0.256$ & $-0.0267$ & $0.258$ & $0.299$ & $-0.0611$ \\
         \hline\hline
    \end{tabular}

    \vspace{0.5cm}
    \begin{tabular}{lccc|ccc|ccc|ccc}
           \multicolumn{13}{c}{$\underline{f({\rm R3}) \;+ \;{\rm H\beta}/L_{\rm UV}\;+\;{\rm SFH}\;+\;{\rm C43}\;+\;n_e({\rm CIII})}$}\vspace{0.2cm}\\
           & \multicolumn{3}{c}{\textbf{\textcolor{eff_sf}{Efficient SF}}} & \multicolumn{3}{c}{\textbf{\textcolor{burst_sf}{Bursty SF}}} & \multicolumn{3}{c}{\textbf{\textcolor{variable_imf}{Variable IMF}}} & \multicolumn{3}{c}{\textbf{\textcolor{high_eff}{High $\epsilon_{\rm ff}$, HN}}} \\
          \hline\hline
           Feature & $\overline{p}_i$ & $\sigma_{p_i}$ & $d_i$ & $\overline{p}_i$ & $\sigma_{p_i}$ & $d_i$ & 
           $\overline{p}_i$ & $\sigma_{p_i}$ & $d_i$ & $\overline{p}_i$ & $\sigma_{p_i}$ & $d_i$ \\
           \hline 
            $\rm R3$ & $0.739$ & $0.156$ & $0.200$ & $0.318$ & $0.222$ & $0.265$ & $0.525$ & $0.241$ & $0.157$ & $0.302$ & $0.271$ & $0.291$ \\
$\rm R3^2$ & $0.57$ & $0.149$ & $0.00$ & $0.150$ & $0.142$ & $-0.00766$ & $0.334$ & $0.237$ & $-0.0726$ & $0.165$ & $0.159$ & $0.0340$ \\
$\rm R3^3$ & $0.442$ & $0.144$ & $-0.0301$ & $0.0697$ & $0.109$ & $-0.0193$ & $0.229$ & $0.223$ & $0.0879$ & $0.0836$ & $0.120$ & $-0.0502$ \\
${\rm H\beta}/L_{\rm UV}$ & $13.5$ & $0.158$ & $-0.0984$ & $13.6$ & $0.232$ & $-0.176$ & $13.5$ & $0.289$ & $-0.152$ & $13.6$ & $0.201$ & $-0.0757$ \\
$\rm SFR_{3}/SFR_{10}$ & $-0.00787$ & $0.17$ & $0.00448$ & $-0.109$ & $0.445$ & $0.0392$ & $0.0688$ & $0.364$ & $0.0671$ & $0.12$ & $0.294$ & $0.0395$ \\
$\rm SFR_{10}/SFR_{30}$ & $0.0434$ & $0.178$ & $0.0259$ & $0.171$ & $0.311$ & $0.0632$ & $0.211$ & $0.269$ & $0.0370$ & $0.222$ & $0.279$ & $0.0461$ \\
$\rm SFR_{30}/SFR_{100}$ & $0.184$ & $0.235$ & $0.0223$ & $0.37$ & $0.265$ & $0.042$ & $0.232$ & $0.253$ & $0.00513$ & $0.23$ & $0.305$ & $0.0189$ \\
$\rm C43$ & $-0.0172$ & $0.327$ & $-0.0525$ & $0.535$ & $0.26$ & $-0.0646$ & $0.298$ & $0.339$ & $-0.115$ & $0.338$ & $0.272$ & $-0.171$ \\
$n_e({\rm CIII})$ & $4.20$ & $0.276$ & $-0.0259$ & $4.08$ & $0.565$ & $-0.00792$ & $3.77$ & $0.67$ & $0.0467$ & $3.07$ & $0.84$ & $0.0188$ \\
         \hline\hline
    \end{tabular}

    \label{tab:R3_recal}
\end{table*}

\appendix

\section{Connecting C43 and N43 as ionization Parameters}
\label{app:C43_N43}

\begin{figure*}
    \centering
    \includegraphics[]{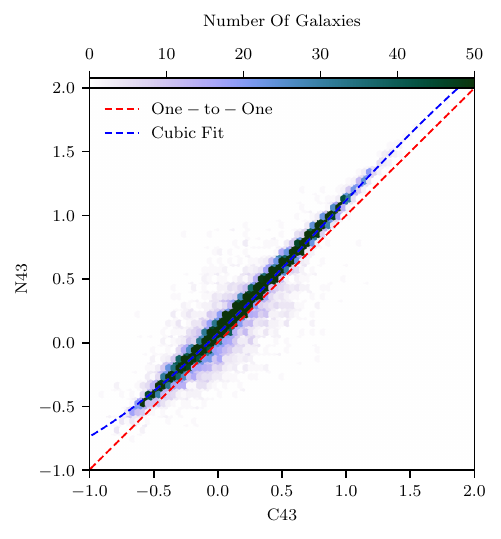}
    \caption{\textbf{Connecting two UV ionisation parameter tracers.} 
    The relation between C43 and N43 (two high-excitation ionisation parameter tracers) is shown, compiled using galaxies from all four {\small MEGATRON} simulations. The tightness of this fit highlights that both tracers are faithful to the ionization state of the ISM, and implies that either can be used interchangeably to infer the $\rm O^{++}$ electron temperature (Figure \ref{fig:O33_C43}) or to mitigate scatter in metallicity calibrations (Figure \ref{fig:R3_SFH_recal}). A cubic fit is provided.}
    \label{fig:C43_N43_cal}
\end{figure*}

Throughout this work, we have focused on C43 as a reliable ionization parameter of the high ionization zone (\citealt{Berg:2021}). To further generalise this approach, Figure \ref{fig:C43_N43_cal} presents a simple calibration between C43 and N43 based on galaxies from all four simulations. As discussed by \cite{Choustikov:2026}, both of these ratios are reliable tracers of ionisation parameter (as opposed to O32, which can be biased in high-density environments, \citealt{Martinez+2025}) independent of star-formation/feedback physics. We measure a cubic fit, given by:

\begin{equation}
    {\rm N43} = 0.069 + 0.977y + 0.120y^2 - 0.049y^3,\;\;\;y = {\rm C43},
\end{equation}
that is remarkably close to a direct linear relationship, due to the fact that both ratios trace gas with a similar ionisation state.

\section{Generalisability of Metallicity Models}
\label{app:model_generalisability}

\begin{figure*}
\centering
    \includegraphics[]{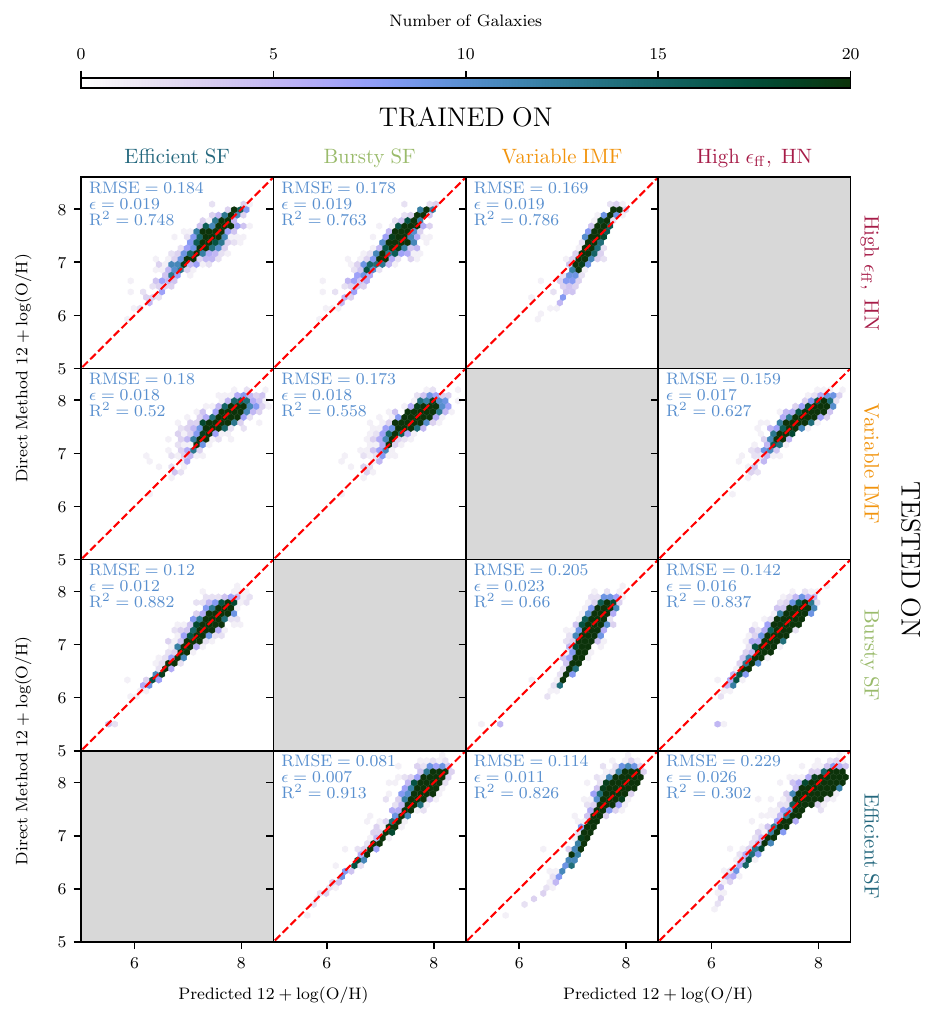}
    \caption{\textbf{Generalisability tests of models when trained on one simulation and applied to others.} 
    Recovery tests of the full model derived in Section \ref{sec:R3_sfh} when trained on one particular {\small MEGATRON} simulation (column) and applied to another (row). To guide the eye, a one-to-one line is provided, as well as the root mean square error, mean relative error, and the coefficient of determination. These provide an estimate of the theoretical uncertainty, in applying any given model to data different from the training set.}
    \label{fig:R3_cal_cross}
\end{figure*}

In Section \ref{sec:R3_sfh}, we presented a number of linear models to improve estimates of metallicity for sources with no auroral line detections. To do this, we made use of the fact that intrinsic scatter in the R3 calibration is driven by ISM conditions mediated by the cycle of bursty star formation. However, models were trained on a single simulation and it is important to test their generalisability and effectively to understand the associated theoretical uncertainty. To do so, Figure \ref{fig:R3_cal_cross} shows recovery tests for the full model (including ${\rm H\beta}/L_{\rm UV}$, SFH properties, C43, and $n_e({\rm CIII})$) as trained on each simulation (columns) onto each other (rows). To guide the eye, we include a one-to-one line, as well as the root mean square error, mean relative error, and coefficient of determination.

Generally, we find that (with the exception of the \IMF\ simulation), models generalise fairly well, though with increased theoretical uncertainty as compared to when applied to the training simulation (see also discussion by \textcolor{blue}{Xing et al., \textit{in prep.}}). This can be attributed to differences in star-formation/feedback physics modifying the enrichment of the ISM, the ISM structure (and therefore emission lines), as well as the typical star formation histories. In particular, we note that the \IMF\ simulation produces a systematic gradient (biasing too high for low-metallicity galaxies), owing to changes to the IMF and assumed stellar SEDs.

\end{document}